\pdfoutput=1
\documentclass[12pt]{iopjournal}

\usepackage{amsmath}
\usepackage{amssymb}
\usepackage{array}
\usepackage{float}
\usepackage{lmodern}

\begin{document}

\articletype{Paper}

\title{PKURF: A Kinetic Full Wave Solver with FDFD Method}

\author{Yiting Yin$^{1,a}$, Ziyu Wang$^{1,2,a,*}$, Pizhao Qin$^{1}$, Liuheng Wu$^{1}$, Andong Xu$^{1,2}$, Yangbo Lou$^{2}$, Tao Jin$^{2}$, Changkun Shao$^{1}$, Xiheng Jin$^{1}$, Kaixuan Fan$^{3}$, Wei Zhang$^{2}$, Xinjun Zhang$^{2}$, Chang Liu$^{1}$, Tieshuan Fan$^{1,2}$, Baonian Wan$^{2,\dagger}$}

\affil{$^1$State Key Laboratory of Nuclear Physics and Technology, School of Physics, Peking University, Beijing 100871, China}

\affil{$^2$Institute of Plasma Physics, Chinese Academy of Sciences, Hefei 230031, China}

\affil{$^3$Institute of Natural Sciences, Shanghai Jiao Tong University, Shanghai 200240, China}

\affil{$^*$Author to whom any correspondence should be addressed.}

\affil{$^\dagger$Corresponding author.}

\affil{$^{a}$These authors contributed equally to this work.}

\email{ziyuwangpku2002@gmail.com and bnwan@ipp.ac.cn}



\begin{abstract}
Ion cyclotron resonance heating (ICRH) heats ions directly in magnetic confinement fusion devices and supports plasma heating and current drive. Full wave solvers for ICRH must combine accurate kinetic physics with efficient numerical solution. The difficulty is greatest in the mode conversion regions of hot plasmas with several ion species, where the kinetic dielectric tensor varies sharply, and PKURF (Plasma Kinetics Upon Radio Frequency) has been developed to deal with it. It uses a toroidal mode expansion and a two dimensional finite-difference frequency-domain (FDFD) method in the poloidal cross section. The kinetic dielectric tensor retains second order finite Larmor radius (FLR) effects and is evaluated locally with the standard plasma dispersion function. PKURF is compared with TORIC for a D(H) mode conversion case similar to the Experimental Advanced Superconducting Tokamak (EAST). The fast wave and mode conversion field structures are consistent with those from TORIC, and the deuterium, hydrogen, and electron power absorption fractions agree closely. A scan of the minority concentration reproduces the TORIC trends, with the electron channel agreeing closely. The solver is further applied to a real EAST discharge in a whole plasma configuration, where a warm fluid core is coupled to a finite element region out to the first wall. The left hand component is localized in the mode conversion layer, with a short wavelength branch, and it is enhanced inside the layer while the average field remains dominated by the right hand component. These results establish PKURF as a validated full wave solver with adjustable poloidal resolution for ICRH modelling.
\end{abstract}

\section{Introduction}

Magnetic confinement fusion devices must increase the fusion triple product to approach ignition conditions, so efficient auxiliary heating is essential for high performance plasma operation. Ion cyclotron resonance heating (ICRH) can directly heat ions and is therefore one of the important auxiliary heating techniques for magnetic confinement fusion devices \cite{ref1}. As plasma temperatures and device parameters increase, limitations of other heating methods become increasingly evident. Ohmic heating is constrained by the heating threshold, while electron cyclotron resonance heating primarily acts on electrons. In addition, because the collision frequency decreases with increasing temperature, the efficiency of ion heating by methods that rely on collisional processes, such as neutral beam injection, is also reduced. Consequently, in high parameter magnetic confinement fusion devices or reactor scale facilities, ICRH is expected to become an important, or even dominant, means of ion heating, and simulations of the core wave field and power deposition are therefore needed.

In multispecies, finite temperature plasmas with nonuniform magnetic fields, wave fields in the ion cyclotron frequency range involve multiple dispersion branches, including fast magnetosonic waves, ion cyclotron waves, and ion Bernstein waves (IBW), accompanied by processes such as cutoffs, resonances, reflections, and mode conversion. In particular, near an ion cyclotron resonance, a fast magnetosonic wave (FW) can couple through mode conversion to a short wavelength kinetic branch and modify the spatial structure of the wave field and the power deposition among different plasma species. This process is sensitive to finite Larmor radius (FLR) effects, resonances with thermal particles, and toroidal geometry effects, so a full wave model must accurately describe the kinetic dielectric tensor of the plasma and the resulting spatial dispersion in complex geometries.

Core ICRH simulations commonly employ a coupled framework that links a full wave code with an evolution code for the velocity distribution function (CQL3D \cite{ref18}, SSFPQL \cite{ref19}, ASCOT \cite{ref20}) or with a transport code (TRANSP \cite{ref21}). The full wave code must select a numerical algorithm that matches the dielectric model, since the model sets the physical assumptions and approximations of the plasma dielectric tensor. The dielectric tensor determines the model's ability to describe kinetic processes such as mode conversion, spatial dispersion, and resonant absorption, while the numerical algorithm affects computational efficiency and the complexity of the mathematical implementation, and existing full wave solvers reflect these choices through spectral methods, finite element methods, external iteration, finite-difference frequency-domain methods, and machine learning surrogate models. Several of these methods can also be coupled together.

These methods have been implemented in several full wave codes, which differ in the dielectric tensor, the numerical method, and the regime they target. Table \ref{tabOverview} summarizes representative codes together with the present solver. The table is intended as an overview of capabilities rather than a ranking. The dielectric tensor treatments include spectral models that retain all orders, the Swanson--Colestock--Kashuba (SCK) kinetic model, polynomial expansions, and local fluid or kinetic models. The numerical methods include spectral, finite element, and finite-difference frequency-domain discretizations, as well as data driven surrogates. These approaches have different strengths, and the choice depends on the problem.

\begin{table}[H]
  \centering
  \caption{Representative approaches for ICRH wave modelling and the present solver. Columns list the dielectric tensor, the numerical method, and the regime and main features.}
  \label{tabOverview}
  \footnotesize
  \setlength{\tabcolsep}{2.5pt}
  \renewcommand{\arraystretch}{1.15}
  \begin{tabular}{@{}>{\raggedright\arraybackslash}p{1.8cm}>{\raggedright\arraybackslash}p{4.4cm}>{\raggedright\arraybackslash}p{3.8cm}>{\raggedright\arraybackslash}p{4.5cm}@{}}
  \hline
  Code & Dielectric tensor & Numerical method & Regime and features \\
  \hline
  AORSA & All orders of $k_\perp\rho$ \cite{ref2} & Toroidal modes, two dimensional spectral & Short wavelength IBWs and high cyclotron harmonics. High accuracy, dense matrix \\
  TORIC & Kinetic tensor from orbit integrals (SCK) \cite{ref3,ref4,ref5} & Poloidal Fourier, radial finite elements & FW and IBW mode conversion. The number of poloidal Fourier modes controls accuracy \\
  LEMan & Cold tensor, with a hot FLR extension \cite{ref6,ref7} & Radial finite elements, three dimensional Fourier & Three dimensional geometry, wall and antenna. Cold and hot options \\
  Van Eester et al. (1D FEM) & Polynomial expansion in $k_\perp$ \cite{ref11,ref12,ref22} & High order differential equation, sparse matrix & Nearly uniform plasma, finite $k_\perp$ range. All FLR terms, sparse matrix \\
  FEMIC & Local hot plasma tensor \cite{ref8,ref9,ref10} & Two dimensional finite elements, toroidal Fourier & Complex geometry, scrape off layer and antenna. Tensor evaluated at each grid point \\
  Petra-M & Cold plasma (Stix) tensor \cite{ref17,ref23} & Three dimensional finite elements & Complex antenna and scrape off layer. Three dimensional geometry \\
  Machine learning & Learned mapping from full wave data \cite{ref13} & Surrogate model & Fast prediction of heating profiles. Requires training data \\
  PKURF (this work) & Local kinetic tensor, FLR terms to second order & Toroidal modes, two dimensional finite-difference frequency-domain & FW--IBW mode conversion, resolution set by the grid. Kinetic tensor, sparse matrix, efficient parallel scaling \\
  \hline
  \end{tabular}

  \smallskip
  {\footnotesize Here dense and sparse describe the matrix structure. A dense matrix has mostly nonzero entries, and a sparse matrix has mostly zero entries. PKURF stands for Plasma Kinetics Upon Radio Frequency.}
\end{table}

The present solver, PKURF (Plasma Kinetics Upon Radio Frequency), targets the regime in which short wavelength IBWs and mode conversion require a poloidal resolution that is set by the grid rather than by a spectral truncation. It uses a local kinetic dielectric tensor with second order FLR effects and the standard plasma dispersion function, and solves the wave equation with a toroidal mode expansion and a two dimensional finite-difference frequency-domain (FDFD) method. The poloidal FDFD treatment does not require the global coupling among poloidal Fourier modes or a poloidal mode truncation. It resolves the mode conversion from FW to IBW and the associated kinetic effects directly on the grid, while keeping the system sparse. The finite-difference frequency-domain method also offers regular computational patterns and straightforward parallel implementation, and its accuracy approaches that of spectral methods with a higher difference order or a refined grid \cite{ref14}.

The rest of this paper is organized as follows. Section 2 introduces the kinetic dielectric tensor treatment, which incorporates second order finite Larmor radius effects and evaluates the standard plasma dispersion function locally, and describes the program settings in detail, while section 3 compares PKURF with the established full wave solver TORIC in wave field structure and power absorption. Section 4 applies the code to a whole plasma EAST discharge and examines the left hand field in the mode conversion layer. Section 5 presents the discussion and conclusions.

\section{Physical model and numerical method}

\subsection{Physical model}

PKURF solves the linear frequency domain Maxwell--Vlasov problem in an axisymmetric toroidal plasma. The plasma dielectric tensor is based on the high frequency current model with finite Larmor radius effects formulated by Brambilla and adopts the Swanson--Colestock--Kashuba (SCK) approximation to retain the principal finite temperature terms relevant to wave propagation, absorption, and mode conversion in the ion cyclotron frequency range \cite{ref3,ref4}. This section presents the equilibrium and geometric assumptions, the full wave governing equation, the local FLR plasma dielectric tensor, spectral representation and two dimensional full wave formulation, and the power absorption model.

\subsubsection{Equilibrium geometry and basic assumptions}

The computational domain is described in toroidal coordinates $\left(\psi,\theta,\varphi\right)$, where $\psi$ is the radial coordinate directed outward from the magnetic axis in the poloidal cross section, and $\theta$ and $\varphi$ are the poloidal and toroidal angles, respectively. For the benchmark with TORIC, this section uses these toroidal coordinates, and the $R$--$Z$ version uses $(\psi,R,Z)$ and is described in section 4. The local major radius is

\[
R(\psi,\theta)=R_0+\psi\cos\theta,
\]

where $R_0$ is the major radius of the magnetic axis. The magnetic field in the present model is

\[
\mathbf{B}_0(\psi,\theta)
=B_{\mathrm{axis}}\frac{R_0}{R(\psi,\theta)}\mathbf{e}_{\zeta},
\]

where $B_{\mathrm{axis}}$ is the magnetic field strength at the magnetic axis and $\mathbf{e}_{\zeta}$ is the toroidal unit vector, which also defines the local direction parallel to the magnetic field. The high frequency electric field is written as

\[
\mathbf{E}=E_{\psi}\mathbf{e}_{\psi}+E_{\theta}\mathbf{e}_{\theta}+E_{\zeta}\mathbf{e}_{\zeta},
\]

where $E_{\zeta}=E_{\parallel}$, while $E_{\psi}$ and $E_{\theta}$ constitute the electric field perpendicular to the equilibrium magnetic field.

Each particle species is assumed to have a Maxwellian velocity distribution, with equilibrium density and temperature denoted by $n_s(\psi,\theta)$ and $T_s(\psi,\theta)$, respectively. The corresponding plasma frequency, cyclotron frequency, and thermal speed are defined as

\[
\omega_{ps}^2=\frac{n_s q_s^2}{\varepsilon_0m_s},\qquad
\Omega_{cs}=\frac{q_sB(\psi,\theta)}{m_s},\qquad
v_{\mathrm{th},s}=\sqrt{\frac{2T_s}{m_s}},
\]

where $B=|\mathbf{B}_0|$, $q_s$ and $m_s$ are the charge and mass of species $s$, respectively, and $T_s$ is expressed in energy units. The model retains the zero Larmor radius current, the ion second order FLR current, electron Landau damping, electron transit time magnetic pumping (TTMP) damping, and the mixed term coupling electron Landau damping and TTMP.

\subsubsection{Frequency domain full wave equation}

All perturbed quantities are assumed to have an $e^{-i\omega t}$ time dependence. In SI units, the high frequency electric field satisfies

\[
\nabla\times\nabla\times\mathbf{E}
=\frac{\omega^2}{c^2}\left(\mathbf{E}+\frac{i}{\omega\varepsilon_0}\mathbf{J}^{\mathrm{P}}\right)+\mathbf{S}_{\mathrm{ant}},
\]

where $\mathbf{J}^{\mathrm{P}}$ is the high frequency plasma current. If the externally applied antenna current is $\mathbf{J}_{\mathrm{ant}}$, then $\mathbf{S}_{\mathrm{ant}}=i\omega\mu_0\mathbf{J}_{\mathrm{ant}}$. Under the SCK approximation, the high frequency current is decomposed as

\[
\mathbf{J}^{\mathrm{P}}=\mathbf{J}^{(0)}+\mathbf{J}_{\mathrm{i}}^{(2)}+\mathbf{J}_{\mathrm{e}}^{(2)},
\]

where $\mathbf{J}^{(0)}$ is the zero order Larmor radius current, containing the zero order dielectric tensor, fundamental ion cyclotron resonance absorption, and electron Landau damping. $\mathbf{J}_{\mathrm{i}}^{(2)}$ is the ion second order FLR current, which contains nonlocal effects and the cyclotron harmonic terms that become important near $\omega\simeq2\Omega_{ci}$ and enables the full wave equation to describe mode conversion from fast waves to ion cyclotron and ion Bernstein waves. $\mathbf{J}_{\mathrm{e}}^{(2)}$ contains electron Landau damping, electron transit time magnetic pumping damping, and their mixed coherent term. Equivalently,

\[
\frac{i}{\omega\varepsilon_0}\mathbf{J}^{\mathrm{P}}
=\left(\boldsymbol{\varepsilon}^{(0)}-\mathbf{I}\right)\cdot\mathbf{E}+\mathcal{Q}_{\mathrm{i}}^{(2)}[\mathbf{E}]+\mathcal{Q}_{\mathrm{e}}^{(2)}[\mathbf{E}],
\]

where $\boldsymbol{\varepsilon}^{(0)}$ is the zero Larmor radius dielectric tensor, and $\mathcal{Q}_{\mathrm{i}}^{(2)}$ and $\mathcal{Q}_{\mathrm{e}}^{(2)}$ are spatial differential operators acting on the electric field. These operators make the plasma current explicitly dependent on the perpendicular spatial derivatives of the electric field and retain perpendicular spatial dispersion in the dielectric tensor up to $O[(k_\perp\rho)^2]$.

\subsubsection{Local kinetic dielectric tensor coefficients}

In the basis $\left(\mathbf{e}_{\psi},\mathbf{e}_{\theta},\mathbf{e}_{\zeta}\right)$, the zero Larmor radius dielectric tensor is

\[
\boldsymbol{\varepsilon}^{(0)}=\begin{pmatrix}S&-iD&0\\iD&S&0\\0&0&P\end{pmatrix},
\]

where

\[
S=\frac{\mathsf{R}+\mathsf{L}}{2},\qquad D=\frac{\mathsf{R}-\mathsf{L}}{2}.
\]

For a given toroidal mode number $n_{\varphi}$, the local parallel wave number in the present magnetic field model is

\[
k_{\parallel}(\psi,\theta)=\frac{n_{\varphi}}{R(\psi,\theta)}.
\]

The local resonance parameter of species $s$ near the $\ell$th cyclotron harmonic is defined as

\[
x_{\ell,s}=\frac{\omega-\ell\Omega_{cs}}{k_{\parallel}v_{\mathrm{th},s}}.
\]

The model uses the standard Fried--Conte plasma dispersion function

\[
Z(x)=\frac{1}{\sqrt{\pi}}\int_{-\infty}^{+\infty}\frac{e^{-u^2}}{u-x}\,\mathrm{d}u,
\]

where the integral is evaluated along the Landau contour, and

\[
Z'(x)=-2\left[1+xZ(x)\right].
\]

The zero order dielectric tensor coefficients are evaluated locally from the plasma parameters at each grid point.

\[
\mathsf{L}=1-\sum_s\frac{\omega_{ps}^2}{\omega^2}\left[-x_{0,s}Z(x_{1,s})\right],
\]

\[
\mathsf{R}=1-\sum_s\frac{\omega_{ps}^2}{\omega^2}\left[-x_{0,s}Z(x_{-1,s})\right],
\]

\[
P=1-\sum_s\frac{\omega_{ps}^2}{\omega^2}x_{0,s}^2Z'(x_{0,s}).
\]

The ion second order FLR dielectric tensor is composed of $\lambda_{\mathrm{i}}^{(2)}$ and $\rho_{\mathrm{i}}^{(2)}$, combined as

\[
\sigma_{\mathrm{i}}^{(2)}=\frac{\lambda_{\mathrm{i}}^{(2)}+\rho_{\mathrm{i}}^{(2)}}{2},\qquad \delta_{\mathrm{i}}^{(2)}=\frac{\rho_{\mathrm{i}}^{(2)}-\lambda_{\mathrm{i}}^{(2)}}{2},
\]

where

\[
\lambda_{\mathrm{i}}^{(2)}=-\frac{1}{2}\sum_{s\in\mathrm{ions}}\frac{\omega_{ps}^2}{\Omega_{cs}^2}\left(\frac{v_{\mathrm{th},s}}{c}\right)^2x_{0,s}Z(x_{2,s}),
\]

\[
\rho_{\mathrm{i}}^{(2)}=\frac{1}{2}\sum_{s\in\mathrm{ions}}\frac{\omega_{ps}^2}{\Omega_{cs}^2}\left(\frac{v_{\mathrm{th},s}}{c}\right)^2\frac{\omega}{\omega+2\Omega_{cs}}.
\]

The electron dielectric tensor coefficients related to FLR are

\[
\lambda_{\mathrm{e}}^{(0)}=-\frac{1}{2}\frac{\omega_{pe}^2}{\Omega_{ce}^2}\left(\frac{v_{\mathrm{th},e}}{c}\right)^2x_{0,e}Z(x_{0,e}),
\]

\[
\zeta_{\mathrm{e}}^{(0)}=\frac{1}{2}\frac{\omega_{pe}^2}{\omega\Omega_{ce}^2}\left(\frac{v_{\mathrm{th},e}}{c}\right)^2x_{0,e}^2Z'(x_{0,e}).
\]

These coefficients enter the perpendicular divergence, curl, and mixed derivative terms in $\mathcal{Q}_{\mathrm{i}}^{(2)}$ and $\mathcal{Q}_{\mathrm{e}}^{(2)}$, respectively. PKURF uses the standard $Z$ function in place of the toroidal plasma dispersion function (TPDF) that Brambilla uses to evaluate orbit integrals along magnetic field lines in a toroidal plasma \cite{ref4}. The present model therefore describes the kinetic dielectric tensor determined by the local $B$, $k_{\parallel}$, density, and temperature. It includes local Doppler broadening and perpendicular spatial dispersion up to $O[(k_{\perp}\rho)^2]$, but does not include the complete particle orbit integrals, toroidal resonance broadening, or parallel nonlocal effects arising from toroidal magnetic field inhomogeneity.

The second order expansion is no longer valid once the mode converted IBW wavelength becomes short, and it then underestimates the electron Landau damping of that branch. Away from the mode conversion layer the perpendicular wavelength of the IBW decreases rapidly, so that the small Larmor radius parameter of the majority ions approaches or exceeds unity. In this regime the electromagnetic terms of the FLR dielectric tensor cancel in the dispersion relation and largely suppress the electron Landau damping of the short wavelength branch. That cancellation holds only to first order in the ion Larmor radius parameter $\tilde\lambda_i$, so the damping should recover as the IBW wavelength decreases, but the expansion that produced the cancellation is no longer valid there, and the power that should be deposited is lost. Following Brambilla \cite{ref4}, an imaginary part is therefore added to the second order ion coefficient,

\[
\delta\sigma^{(2)}=-i\,\sigma_{\mathrm{i}}^{(2)}\frac{\operatorname{Im}\left(n_\perp^2|_{\mathrm{IBW}}\right)}{\operatorname{Re}\left(n_\perp^2|_{\mathrm{IBW}}\right)},\qquad \operatorname{Re}\left(n_\perp^2|_{\mathrm{IBW}}\right)>0,
\]

where $n_\perp^2|_{\mathrm{IBW}}$ is the perpendicular refractive index of the IBW branch. It is obtained at each grid point from the almost electrostatic dispersion relation

\[
0=\sum_{s\in\mathrm{ions}}\frac{\omega_{ps}^2}{\Omega_{cs}^2}\left[\frac{1-I_0(\tilde\lambda_s)e^{-\tilde\lambda_s}}{\tilde\lambda_s}-\sum_{n=1}^{\infty}\frac{2I_n(\tilde\lambda_s)e^{-\tilde\lambda_s}}{\tilde\lambda_s}\frac{\hat\omega_s^2}{\hat\omega_s^2-n^2}\right]+\frac{n_\parallel^2P}{n_\perp^2-P},
\]

with $\tilde\lambda_s=k_\perp^2v_{\mathrm{th},s}^2/(2\Omega_{cs}^2)$, $\hat\omega_s=\omega/\Omega_{cs}$, and $P$ the zero order parallel dielectric tensor component defined above. Because the selected root is damped, $\tilde\lambda_s$ is complex and the modified Bessel functions $I_n$ are evaluated for complex argument. The added term enters the ion differential operator $\mathcal{Q}_{\mathrm{i}}^{(2)}$ in exactly the same place as the collisionless coefficient, with $\sigma_{\mathrm{i}}^{(2)}$ replaced by $\sigma_{\mathrm{i}}^{(2)}+\delta\sigma^{(2)}$. The power that it absorbs is attributed to the electron channel. Modifying $P$ would mainly change the electron Landau damping of the compressional wave, which is not the intended effect. The factor multiplying $\sigma^{(2)}$ in the ion operator is approximately $|E_\parallel/E_\perp|^2$ for the IBW, so the damping introduced by the correction is proportional to $|E_\parallel|^2$, which is the form required for electron absorption of the IBW. The construction leaves the structure of the wave equations unchanged and does not affect the damping of the fast wave or the efficiency of mode conversion. In the code the correction is switched off where the IBW does not propagate, is excluded from the magnetic axis, and is tapered smoothly to zero across the mode conversion layer, so that its spatial variation does not act as a source term in the difference stencils. Its magnitude carries a single calibration constant, fixed once for the reference configuration by matching the share of the IBW electron channel to the reference value, and the same constant is then used in every other run reported here.

\subsubsection{Spectral representation and two dimensional full wave formulation}

Axisymmetric equilibrium decouples different toroidal mode numbers. The electric field and antenna source can be expanded as

\[
E_{\alpha}(\psi,\theta,\varphi)=\sum_{n_{\varphi}}E_{\alpha}^{(n_{\varphi})}(\psi,\theta)e^{in_{\varphi}\varphi},
\]

\[
S_{\mathrm{ant},\alpha}(\psi,\theta,\varphi)=\sum_{n_{\varphi}}S_{\mathrm{ant},\alpha}^{(n_{\varphi})}(\psi,\theta)e^{in_{\varphi}\varphi}.
\]

For each $n_{\varphi}$, the toroidal derivative becomes

\[
\frac{\partial}{\partial\varphi}\rightarrow in_{\varphi},
\]

while the radial and poloidal derivatives remain $\partial_{\psi}$ and $\psi^{-1}\partial_{\theta}$, respectively. Expanding the Maxwell operator and high frequency current operator according to the toroidal coordinate metric gives the two dimensional, three component full wave equation

\[
\sum_{\beta=\psi,\theta,\zeta}\mathcal{L}_{\alpha\beta}^{(n_{\varphi})}\left(\psi,\theta,\partial_{\psi},\partial_{\theta}\right)E_{\beta}^{(n_{\varphi})}=S_{\mathrm{ant},\alpha}^{(n_{\varphi})},\qquad \alpha=\psi,\theta,\zeta.
\]

The operator $\mathcal{L}_{\alpha\beta}^{(n_{\varphi})}$ contains the Maxwell wave operator in toroidal coordinates, the local zero order dielectric tensor, and the ion and electron FLR differential tensor terms. Unlike TORIC, which uses a poloidal spectral representation, PKURF does not expand the poloidal wave field in Fourier modes. Instead, it solves the above partial differential equation directly in the $\left(\psi,\theta\right)$ plane. Consequently, the short wavelength structures and poloidal asymmetries generated by mode conversion are represented directly on the two dimensional spatial grid, without reconstruction using a large number of poloidal Fourier modes.

\subsubsection{Power absorption model and scope}

For any absorption channel $a$, the time averaged power delivered by the high frequency electric field to the plasma is

\[
p_a=\frac{1}{2}\operatorname{Re}\left(\mathbf{E}^{*}\cdot\mathbf{J}_a\right).
\]

PKURF separately calculates fundamental ion cyclotron absorption, ion second harmonic absorption, electron Landau damping, electron transit time magnetic pumping damping, the electron mixed term, and the electron Landau damping of the mode converted IBW from the skew Hermitian parts of the respective dielectric tensor coefficients. Fundamental ion absorption is determined by $\operatorname{Im}(\mathsf{L})$ and the left hand electric field component $E_+=(E_{\psi}+iE_{\theta})/\sqrt{2}$. Electron Landau damping is determined by $\operatorname{Im}(P)$ and $E_{\parallel}$. Ion second harmonic absorption is determined by $\operatorname{Im}(\lambda_{\mathrm{i}}^{(2)})$, while electron magnetic pumping, the electron mixed term, and the IBW electron Landau damping are determined by $\operatorname{Im}(\lambda_{\mathrm{e}}^{(0)})$, $\operatorname{Im}(\zeta_{\mathrm{e}}^{(0)})$, and $\operatorname{Im}(\delta\sigma^{(2)})$ respectively, combined with the corresponding perpendicular electric field derivatives. The IBW channel is the only one of these that the standard second order expansion does not fully capture. The total absorbed power in each channel is obtained by integrating the power density over the computational domain.

The model describes fast magnetosonic wave propagation in toroidal geometry, fundamental and second harmonic ion absorption, electron Landau and transit time magnetic pumping damping, the electron Landau damping of the mode converted IBW, and mode conversion from FW to IBW driven by perpendicular spatial dispersion under the second order FLR approximation. The model is limited by the SCK second order FLR approximation and the local $Z$-function treatment. The model does not include arbitrary order $k_{\perp}\rho$ dielectric tensor terms, diamagnetic terms driven by equilibrium gradients, poloidal magnetic field effects, or the complete parallel particle orbit integrals represented by the TPDF. The IBW correction is a single scalar increment to the second order ion coefficient. It restores the damping of the mode converted branch in the regime considered here. The second order expansion itself remains limited to small $k_\perp\rho$.

\subsection{Numerical method}

For each toroidal mode number $n_{\varphi}$, the three component full wave equations in section 2.1 form a variable coefficient system of partial differential equations on the $\left(\psi,\theta\right)$ plane. PKURF applies the finite-difference frequency-domain (FDFD) method in both the radial and poloidal directions, so that the spatial derivatives in the second order FLR dielectric tensor act directly on the two dimensional wave field. Because each difference operator couples only a finite number of neighboring grid points, discretization yields a sparse linear system and avoids the global coupling of all Fourier modes in a poloidal spectral method.

\subsubsection{Two dimensional finite-difference frequency-domain method}

Let the numbers of radial and poloidal grid points be $N_{\psi}$ and $N_{\theta}$. The present implementation uses a uniform grid,

\[
\psi_i=i\Delta\psi,\qquad \theta_j=j\Delta\theta,
\]

\[
\Delta\psi=\frac{\psi_{\max}}{N_{\psi}-1},\qquad \Delta\theta=\frac{2\pi}{N_{\theta}},
\]

where $i=0,1,\ldots,N_{\psi}-1$ and $j=0,1,\ldots,N_{\theta}-1$. First, second, and mixed derivatives at interior points are approximated with second order central differences. For an arbitrary grid function $f_{i,j}$,

\[
\left.\frac{\partial f}{\partial\psi}\right|_{i,j}\simeq\frac{f_{i+1,j}-f_{i-1,j}}{2\Delta\psi},\qquad \left.\frac{\partial^2 f}{\partial\psi^2}\right|_{i,j}\simeq\frac{f_{i+1,j}-2f_{i,j}+f_{i-1,j}}{\Delta\psi^2},
\]

\[
\left.\frac{\partial^2 f}{\partial\psi\partial\theta}\right|_{i,j}\simeq\frac{f_{i+1,j+1}-f_{i+1,j-1}-f_{i-1,j+1}+f_{i-1,j-1}}{4\Delta\psi\Delta\theta}.
\]

Poloidal derivatives use the same forms. The local truncation error at interior points is therefore $O\left(\Delta\psi^2+\Delta\theta^2\right)$. For variable coefficient FLR terms, the dielectric tensor coefficients are first evaluated from $B$, $n_s$, $T_s$, and $k_{\parallel}$ at each grid point, and the coefficients and field derivatives are then discretized in the operator order specified by the governing equations. This avoids incorrectly replacing $\nabla\cdot\left(a\nabla\mathbf{E}\right)$ by $a\nabla^2\mathbf{E}$. The standard plasma dispersion function $Z$ is evaluated using a Pad\'e expansion \cite{ref15}. Its values and the coefficients $S$, $D$, $P$, $\sigma_{\mathrm{i}}^{(2)}$, $\delta_{\mathrm{i}}^{(2)}$, $\lambda_{\mathrm{e}}^{(0)}$, and $\zeta_{\mathrm{e}}^{(0)}$ are computed and cached pointwise before matrix assembly.

With this discretization, each interior point couples only to itself, neighboring radial and poloidal points, and diagonal points involved in the mixed derivatives. Thus, the short wavelength structures produced by second order FLR spatial dispersion are controlled by the local grid resolution rather than by truncation of poloidal Fourier modes.

\subsubsection{Magnetic axis regularity and boundary conditions}

The poloidal direction is periodic.

\[
\mathbf{E}_{i,-1}=\mathbf{E}_{i,N_{\theta}-1},\qquad \mathbf{E}_{i,N_{\theta}}=\mathbf{E}_{i,0}.
\]

At $\psi=0$, the toroidal coordinate grid collapses to one physical point, while $\mathbf{e}_{\psi}$ and $\mathbf{e}_{\theta}$ still vary with $\theta$ and the $\psi^{-1}$ and $\psi^{-2}$ terms in the full wave equations are undefined. The axis is therefore represented by one centre point rather than a ring of independent toroidal coordinate points. With $x=\psi\cos\theta$, $y=\psi\sin\theta$, and $\mathbf{e}_z=\mathbf{e}_{\zeta}$, PKURF records the three unknowns at the axis in the fixed Cartesian basis $\left(\mathbf{e}_x,\mathbf{e}_y,\mathbf{e}_z\right)$.

\[
\mathbf{E}_0=E_{0x}\mathbf{e}_x+E_{0y}\mathbf{e}_y+E_{0z}\mathbf{e}_z.
\]

For uniform numbering along radial grid lines, toroidal components labeled by $\theta_j$ are retained at $i=0$ in storage. They are projections of the same central electric field, not independent physical degrees of freedom.

\[
E_{\psi}(0,\theta_j)=E_{0x}\cos\theta_j+E_{0y}\sin\theta_j,
\]

\[
E_{\theta}(0,\theta_j)=-E_{0x}\sin\theta_j+E_{0y}\cos\theta_j,\qquad E_{\zeta}(0,\theta_j)=E_{0z}.
\]

At the centre, the original equations are rewritten in Cartesian differential form,

\[
\left.\sum_{b=x,y,z}\mathcal{L}_{ab}^{(n_{\varphi}),\mathrm{cart}}\left(\partial_x,\partial_y,\frac{in_{\varphi}}{R_0}\right)E_b\right|_{x=y=0}=S_{\mathrm{ant},a}(0),\qquad a=x,y,z.
\]

These equations determine $E_{0x}$, $E_{0y}$, and $E_{0z}$ and couple the centre to the first ring $i=1$ through spatial derivatives. At the centre, $S$, $D$, $P$, and the FLR coefficients are evaluated from the unique axis values of $B$, $n_s$, and $T_s$, with the toroidal derivative set to $in_{\varphi}/R_0$. Let $h=\Delta\psi$. The Cartesian field on the $i=1$ ring is

\[
E_x(1,j)=E_{\psi}(1,j)\cos\theta_j-E_{\theta}(1,j)\sin\theta_j,
\]

\[
E_y(1,j)=E_{\psi}(1,j)\sin\theta_j+E_{\theta}(1,j)\cos\theta_j,\qquad E_z(1,j)=E_{\zeta}(1,j).
\]

For any Cartesian field component or dielectric tensor coefficient $F$,

\[
\left.\frac{\partial F}{\partial x}\right|_0\simeq\frac{F_{1,0}-F_{1,N_{\theta}/2}}{2h},\qquad \left.\frac{\partial F}{\partial y}\right|_0\simeq\frac{F_{1,N_{\theta}/4}-F_{1,3N_{\theta}/4}}{2h},
\]

\[
\left.\frac{\partial^2F}{\partial x^2}\right|_0\simeq\frac{F_{1,0}-2F_0+F_{1,N_{\theta}/2}}{h^2},
\]

\[
\left.\frac{\partial^2F}{\partial y^2}\right|_0\simeq\frac{F_{1,N_{\theta}/4}-2F_0+F_{1,3N_{\theta}/4}}{h^2},
\]

\[
\left.\frac{\partial^2F}{\partial x\partial y}\right|_0\simeq\frac{F_{1,N_{\theta}/8}-F_{1,3N_{\theta}/8}+F_{1,5N_{\theta}/8}-F_{1,7N_{\theta}/8}}{2h^2}.
\]

The derivatives $\partial_x\sigma$, $\partial_y\sigma$, $\partial_x\delta$, $\partial_y\delta$, $\partial_x\zeta$, and $\partial_y\zeta$ appearing in the ion FLR and electron mixed terms are evaluated using the same directional points. The centre therefore couples to the four cardinal and four diagonal points on the first ring. Since this stencil explicitly uses eight equally spaced directions, the present implementation requires $N_{\theta}$ to be a multiple of 8.

The outer radial boundary is

\[
\left.\frac{\partial E_{\psi}}{\partial\psi}\right|_{\psi_{\max}}=0,\qquad E_{\theta}(\psi_{\max},\theta)=0,\qquad E_{\zeta}(\psi_{\max},\theta)=0,
\]

with the first condition implemented by the one sided difference $E_{\psi,N_{\psi}-1,j}=E_{\psi,N_{\psi}-2,j}$. The antenna excitation is included as a prescribed complex current source, with toroidal spectral components specified independently for different $n_{\varphi}$.

\subsubsection{Sparse linear system and solution}

Let the total number of two dimensional grid points be $N=N_{\psi}N_{\theta}$. Combining the interior equations, poloidal periodicity, outer boundary conditions, and magnetic axis regularity gives

\[
\mathbf{A}^{(n_{\varphi})}\mathbf{x}^{(n_{\varphi})}=\mathbf{b}^{(n_{\varphi})}.
\]

The vector $\mathbf{x}^{(n_{\varphi})}$ contains the three grid electric field components and the three centre unknowns $E_{0x}$, $E_{0y}$, and $E_{0z}$, so the present system has order $3N+3$. The vector $\mathbf{b}^{(n_{\varphi})}$ is the complex source vector associated with the antenna excitation. Three component coupling, variable coefficient differential terms, and dissipative dielectric tensor terms make $\mathbf{A}^{(n_{\varphi})}$ a generally complex nonsymmetric matrix, while local finite difference coupling preserves its sparse structure.

Only nonzero matrix entries are stored, in compressed sparse row (CSR) format. Local dielectric tensor evaluation and matrix assembly are parallelized with OpenMP. For each $n_{\varphi}$, reordering, symbolic factorization, numerical LU factorization, and back substitution are performed with the complex nonsymmetric sparse direct solver PARDISO in the Intel oneAPI Math Kernel Library. Because $k_{\parallel}$ and the toroidal derivative depend on $n_{\varphi}$, the dielectric tensor coefficients and system matrix are constructed and solved independently for each toroidal mode number.

\subsubsection{Wave field reconstruction and power calculation}

After obtaining $E_{\psi}^{(n_{\varphi})}$, $E_{\theta}^{(n_{\varphi})}$, and $E_{\zeta}^{(n_{\varphi})}$, the perpendicular field is converted to circularly polarized components.

\[
E_{+}^{(n_{\varphi})}=\frac{E_{\psi}^{(n_{\varphi})}+iE_{\theta}^{(n_{\varphi})}}{\sqrt{2}},\qquad E_{-}^{(n_{\varphi})}=\frac{E_{\psi}^{(n_{\varphi})}-iE_{\theta}^{(n_{\varphi})}}{\sqrt{2}}.
\]

The three dimensional field is reconstructed from the antenna toroidal spectrum as

\[
\mathbf{E}(\psi,\theta,\varphi)=\sum_{n_{\varphi}}\mathbf{E}^{(n_{\varphi})}(\psi,\theta)e^{in_{\varphi}\varphi}.
\]

Fundamental ion absorption, ion second harmonic absorption, electron Landau damping, electron transit time magnetic pumping damping, the electron mixed term, and the IBW electron Landau damping are calculated from the solved electric field using the same difference operators as in the full wave equation. For toroidally averaged power deposition, cross terms between different $n_{\varphi}$ vanish by Fourier orthogonality. The total absorbed power is therefore obtained by summing the independent contributions of all toroidal modes.

The procedure above establishes a complete computational chain from the local plasma dielectric tensor and two dimensional full wave equation to the reconstructed wave field and the power deposition of each channel. The discretization accuracy and physical dielectric tensor must still be assessed using independent results. Section 3 presents representative PKURF results and compares them with the established full wave solver TORIC under common parameters and normalization conventions, examining both spatial wave field structures and power absorption channels.

\section{Computational results and benchmark tests}

\subsection{Benchmark configuration and comparison standard}

ICRH in a tokamak relies on a chain of coupled physical processes. We consider fast wave propagation in the plasma, represent the antenna as a prescribed current source, and leave aside the radio frequency sheath and the first wall. The fast wave is governed by the cold plasma dispersion relation. As it propagates, it can heat the minority ions at the fundamental frequency and the main plasma at the second or higher harmonics. When it reaches the ion--ion hybrid layer, it can convert into ion Bernstein waves (IBW) and ion cyclotron waves (ICW). Electron Landau damping of the IBW is also important. These processes occur in sequence, so a deviation in any stage can make the whole chain inaccurate. The benchmark therefore tests the wave field, the power partition, and the computational efficiency.

The comparison is performed between two codes (TORIC and PKURF) that differ in their numerical formulations. Both codes use a Fourier series superposition in the toroidal direction. TORIC \cite{ref4} is a widely used spectral code. It applies a Fourier transform in the poloidal direction and a cubic finite element discretization in the radial direction. The poloidal Fourier representation requires many modes because ICRH has no poloidal symmetry on the flux surfaces and the IBW wavelength is very short. The electron Landau damping of the IBW is the quantity most sensitive to the poloidal bandwidth, defined as the range of poloidal mode numbers that the discretization can represent. TORIC therefore truncates the poloidal mode number, so high-$m$ content beyond the truncation cannot be represented. PKURF is the two dimensional full wave solver developed in this work. It employs the finite-difference frequency-domain (FDFD) method in polar coordinates and solves for $E_\parallel$ together with the remaining field components directly on the same grid, without any poloidal spectral truncation. To compare the simulation results of the two codes, we focus on the two dimensional poloidal cross sections and compare the power absorption fractions of the deuterium, hydrogen, and electron channels, and the two dimensional power deposition. We further introduce the complex coherence
\[
\gamma=\frac{\left|\langle E^{\mathrm{TORIC}},E^{\mathrm{PKURF}}\rangle\right|}{\lVert E^{\mathrm{TORIC}}\rVert\,\lVert E^{\mathrm{PKURF}}\rVert}\in[0,1],
\]
where $\langle\mathbf{a},\mathbf{b}\rangle=\int \mathbf{a}^{*}\cdot\mathbf{b}\,\mathrm{d}A$ is the inner product over the poloidal cross section, $\lVert\mathbf{a}\rVert=\sqrt{\langle\mathbf{a},\mathbf{a}\rangle}$ is the induced $L_2$ norm, and the absolute value makes $\gamma$ real and bounded between 0 and 1. This normalized inner product measures the difference between the two complex field solutions. Previous comparisons between codes \cite{ref9,ref10} report power absorption fractions but not a pointwise complex coherence, which we add here as an additional metric. The two codes are developed and maintained independently, and their inputs were set independently, so their agreement is an external standard.

The benchmark case is a D(H) mode conversion discharge, that is, a deuterium (D) plasma with a hydrogen (H) minority, similar to the Experimental Advanced Superconducting Tokamak (EAST). The main parameters are $B_0=2.5\ \mathrm{T}$, $\omega=2\pi\times37\ \mathrm{MHz}$, $R_0=1.85\ \mathrm{m}$, $a=0.45\ \mathrm{m}$ (with the last closed flux surface of TORIC at $r=0.4275\ \mathrm{m}$), 95\% D $+$ 5\% H, $n_e=5\times10^{19}\ \mathrm{m^{-3}}$, $T_e=T_i=5\ \mathrm{keV}$, a single toroidal mode number $n_\varphi=18$, and a realistic limiter arc antenna. This case is selected because $\omega$ lies slightly below the deuterium fundamental frequency at $R_0$, so that the ion--ion hybrid layer is located inside the plasma, a classic ICRH regime in which both ICW and IBW are excited, and it exercises all of the processes listed above at once. The following subsections present the comparison results for the wave field structure, power absorption, and computational efficiency.

\subsection{Wave field structure in the flux surface normal and poloidal cross section}

\begin{figure}[htbp]
  \centering
  \includegraphics[width=\textwidth]{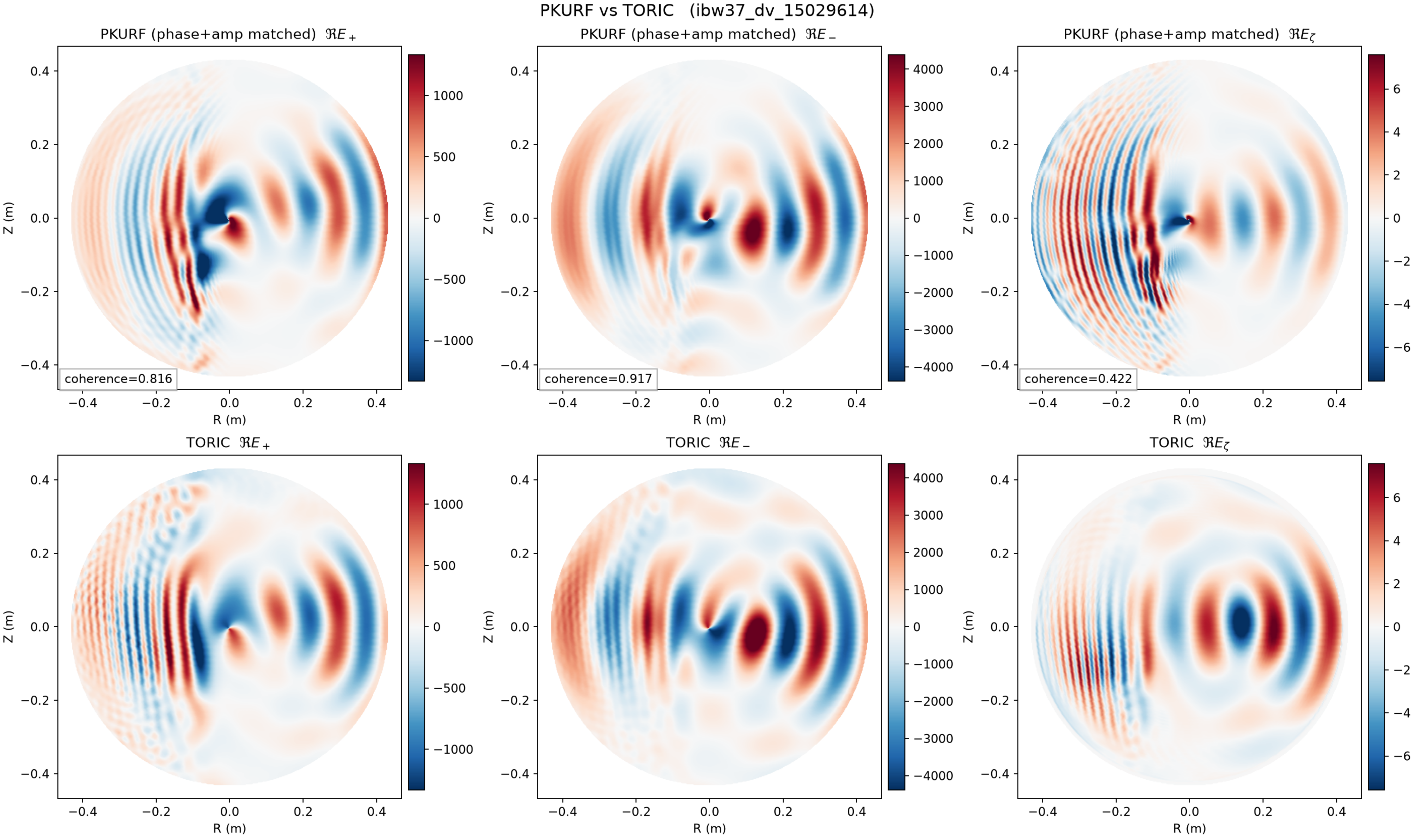}
  \caption{Pointwise comparison of the two dimensional wave field. The top row shows PKURF and the bottom row shows TORIC (amplitudes and global phases aligned). From left to right, the columns show $\mathrm{Re}(E_+)$ (left hand electric field), $\mathrm{Re}(E_-)$ (right hand electric field), and $\mathrm{Re}(E_\zeta)$ (parallel component).}
  \label{fig1}
\end{figure}

Figure 1 compares the two dimensional wave fields directly. With the parameters chosen above, the resonance layer is placed in the inner region of the plasma, and mode conversion occurs when the fast wave reaches this layer. Both codes show wave structures with similar wavelengths and amplitudes. The large scale pattern of $\mathrm{Re}(E_-)$ oscillates with the same radial wavelength and at the same positions, and it has the same up–down symmetry about the midplane, which indicates that the two codes agree on the fast wave propagation and on the position of the resonance layer. The fine radial stripes on the high field side ($R<1.85\ \mathrm{m}$) start at the same radius and have the same spacing in the two codes, showing that mode conversion produces IBWs of the same wavelength, and the stripes in $\mathrm{Re}(E_+)$ coincide as well, showing that the mode conversion efficiency and the IBW polarization are correct. The phase of the electric field near the antenna also differs little between the codes. Figure 2 shows the same PKURF fields in the $R$--$Z$ plane for direct comparison with the original TORIC output.

Quantitatively, the complex coherence of $\mathrm{Re}(E_-)$ is 0.917 and that of $\mathrm{Re}(E_+)$ is 0.816.

\begin{figure}[htbp]
  \centering
  \includegraphics[width=0.85\textwidth]{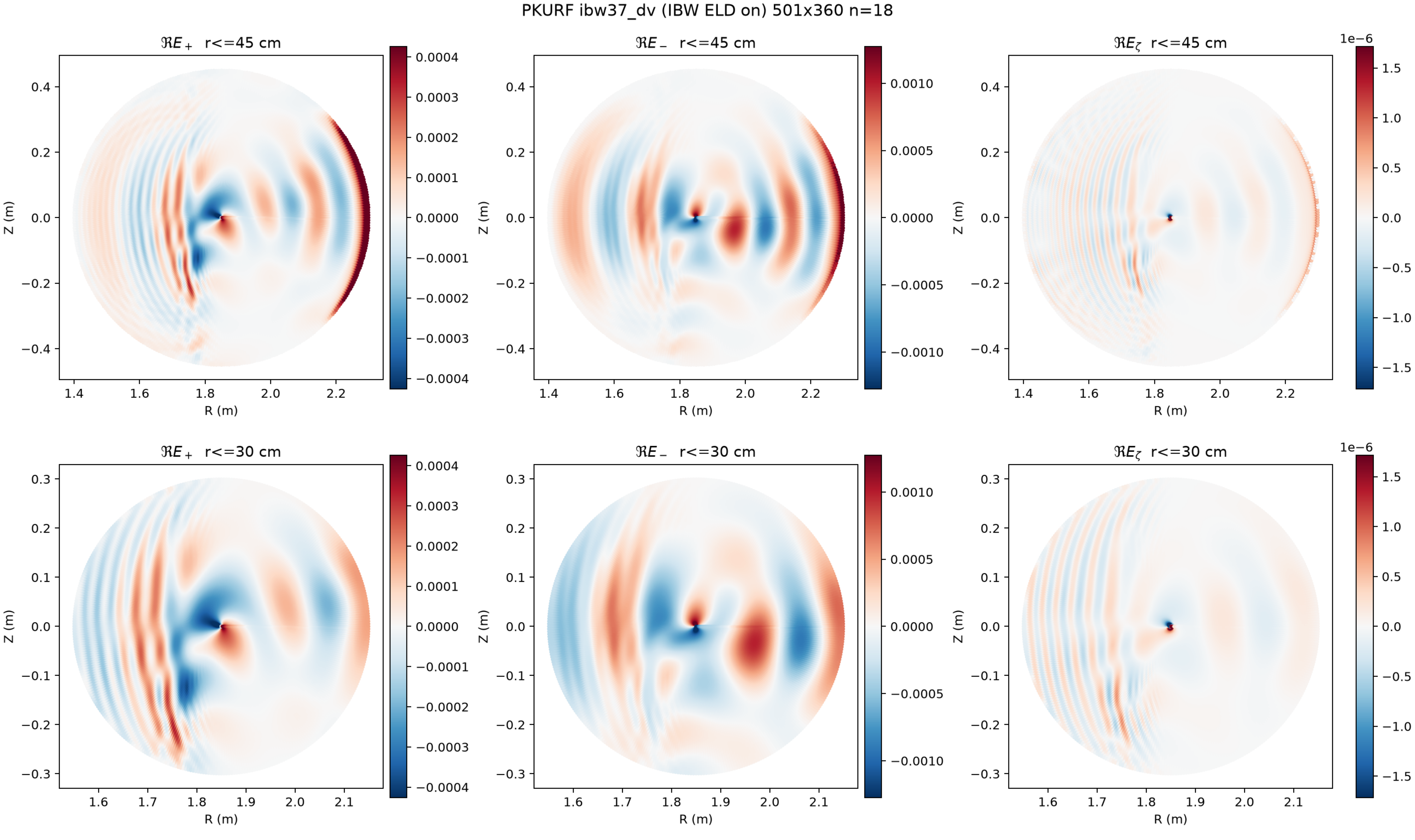}
  \caption{Wave fields computed by PKURF alone in the $R$--$Z$ plane at two radial windows, shown for direct visual comparison with the original TORIC output.}
  \label{fig2}
\end{figure}

\subsection{Power absorption}

\begin{figure}[htbp]
  \centering
  \includegraphics[width=\textwidth]{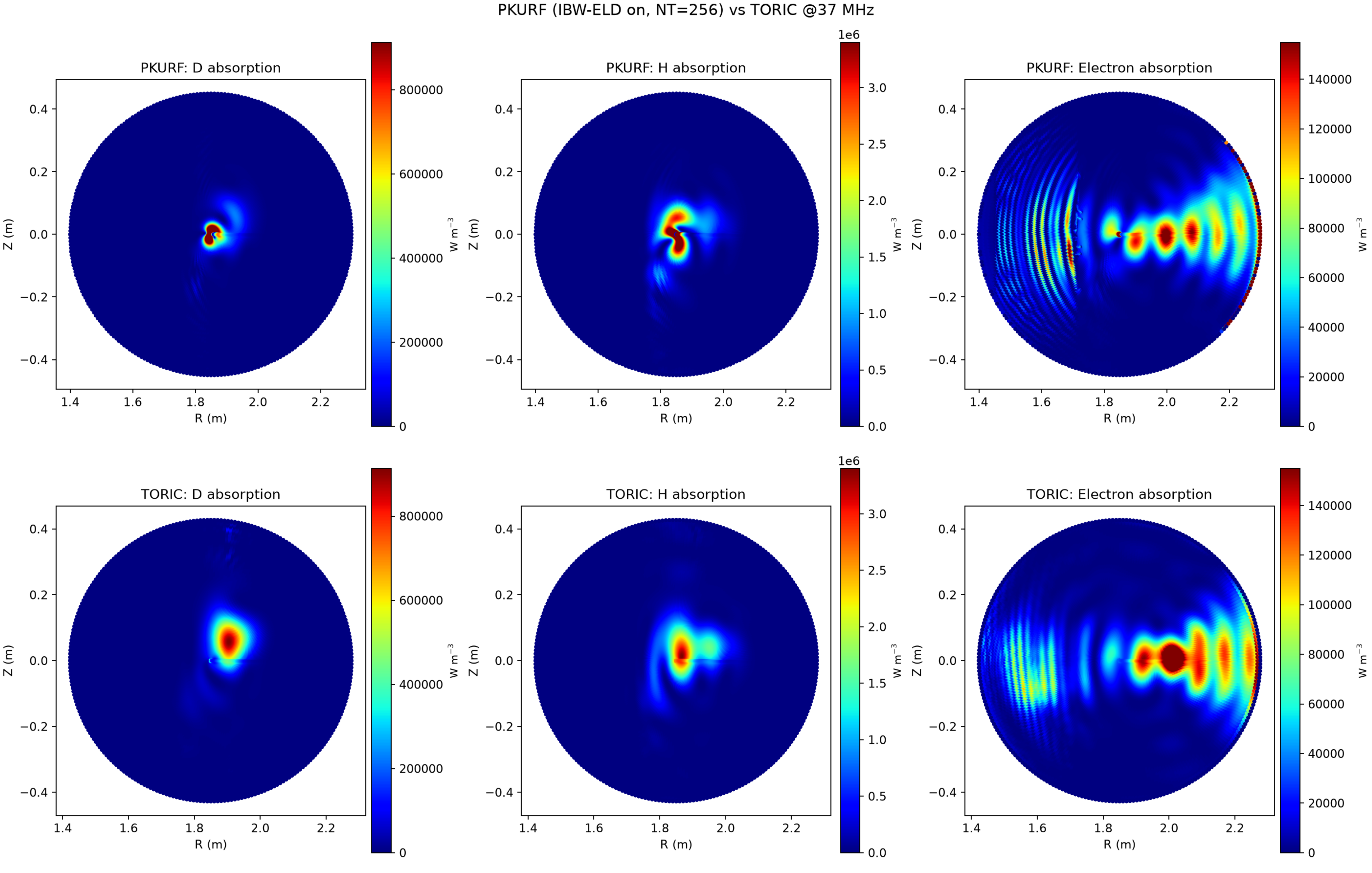}
  \caption{Power deposition in the D, H, and electron channels, in $\mathrm{W\,m^{-3}}$, normalized to 1 MW. Top row, PKURF. Bottom row, TORIC. The PKURF colour scale is capped for display.}
  \label{fig3}
\end{figure}

The channel power absorption fractions are listed in table \ref{tab1}. All three power absorption fractions agree with TORIC to within 2.4 percentage points (pp).

\begin{table}[htbp]
  \centering
  \caption{Power absorption fractions of the three channels compared with TORIC (total absorbed power normalized to 1 MW).}
  \label{tab1}
  \small
  \begin{tabular}{lccc}
  \hline
   & D \% & H \% & Electron \% \\
  \hline
  PKURF & 15.74 & 67.72 & 16.53 \\
  TORIC ($r\le0.4275\ \mathrm{m}$) & 14.49 & 70.07 & 15.44 \\
  \hline
  \end{tabular}
\end{table}

The two dimensional deposition maps in figure 3, drawn on a common colour scale in each channel, confirm this agreement. The PKURF colour scale is capped at the peak value of the corresponding TORIC channel to suppress the unphysical power density spikes on the magnetic axis grid points. In both codes the H absorption forms a compact cluster of deposition spots near the plasma centre, the D absorption is concentrated in a single localized region in the central part of the cross section, and the electron absorption shows the same fine radial stripes on the high field side and the same row of localized spots along the midplane. The channel power absorption fractions in table \ref{tab1} differ by 1.25 pp (D), 2.35 pp (H), and 1.09 pp (electron), with the H channel dominant in both codes at about 70\% of the absorbed power, and a local excess of electron power appears at the outermost antenna grid point ($r=0.4491\ \mathrm{m}$). It lies entirely outside the last closed flux surface and comes from the local treatment of the boundary region, so it does not affect the comparison inside the surface.

The pointwise comparisons in Sections 3.2 and 3.3 are performed at a single operating point, so this section extends the validation into parameter space by scanning the minority (H) concentration over $\eta=6\%$--$20\%$ with all other conditions fixed, to test whether the two codes respond consistently as the mode conversion layer moves with $\eta$.

\subsubsection{A baseline case for the $\eta$ scan}

In the main benchmark the equilibria and antenna geometries of the two codes have different origins (PKURF uses the real EAST limiter geometry, while TORIC uses an EFIT (Equilibrium Fitting) equilibrium), so the $\eta$ trend cannot be compared within one common geometry. We therefore set up an analytical case that both codes can configure exactly. It uses a circular cross section with $R_0=1.85\ \mathrm{m}$ and $a=0.45\ \mathrm{m}$, without Shafranov shift or triangularity. The magnetic field is $B_0=2.5\ \mathrm{T}$ and purely toroidal (on the TORIC side, $I_p=1\ \mathrm{kA}$, $q_{\mathrm{axis}}\approx352$, i.e., an equivalent vanishing poloidal field). The frequency is $\omega=2\pi\times37\ \mathrm{MHz}$ with a single toroidal mode $n_\varphi=18$. The density and temperature profiles are uniform, $n_e=5\times10^{19}\ \mathrm{m^{-3}}$ and $T_e=T_i=5\ \mathrm{keV}$, with composition D $+$ $\eta\cdot$H.

Each code uses its standard discretization with the same poloidal grid resolution. PKURF employs $N_r=501$ and $N_\theta=256$, and TORIC employs \texttt{ntt}$=256$, \texttt{nmod}$=127$, and \texttt{nelm}$=450$.

On the TORIC side the analytical profiles cannot be made exactly flat because the profile module requires the edge density to lie below the central value. We therefore take edge/centre $=0.99$ to approximate a uniform profile, and the output confirms central and edge electron densities of $5.000\times10^{13}$ and $4.950\times10^{13}\ \mathrm{cm^{-3}}$, respectively.

\subsubsection{Absorption profiles of different species versus $\eta$}

\begin{figure}[htbp]
  \centering
  \includegraphics[width=\textwidth]{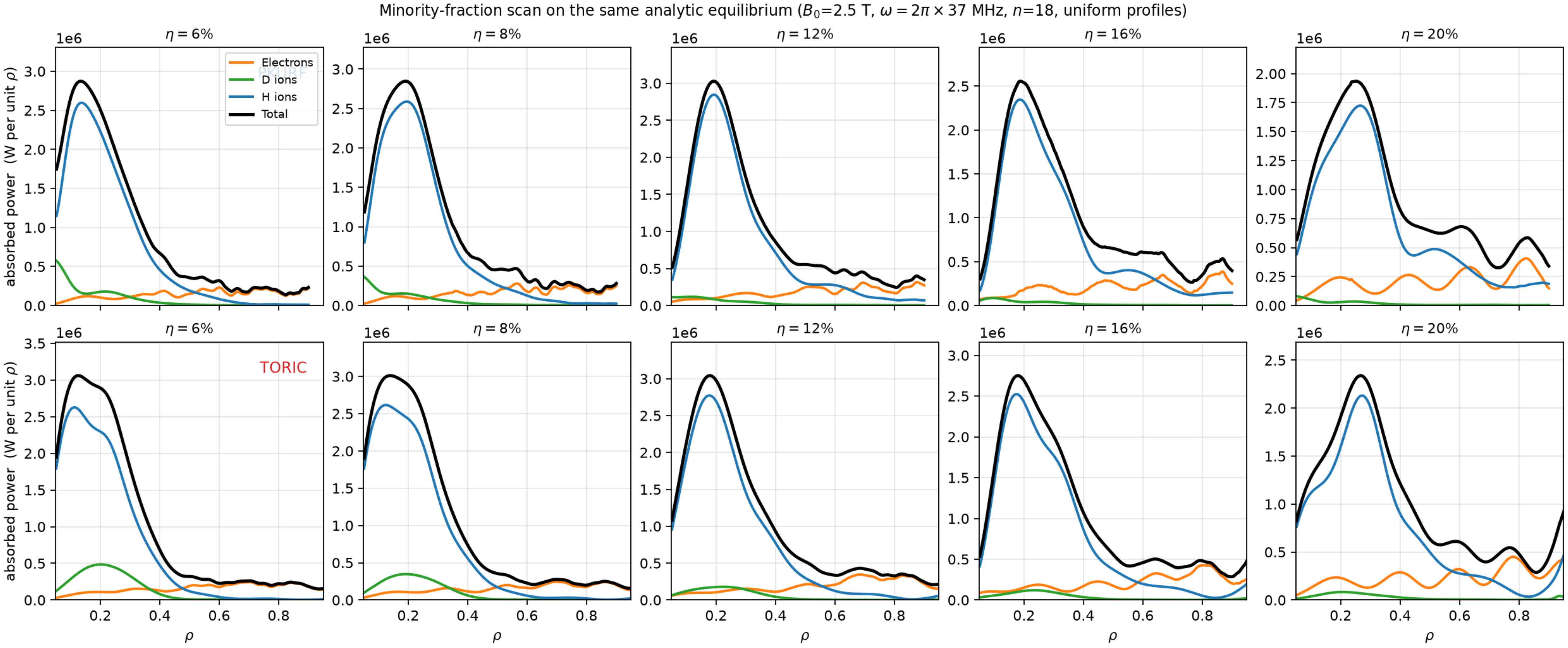}
  \caption{Absorption profiles from the minority concentration scan. Top row, PKURF. Bottom row, TORIC. Columns, $\eta=6/8/12/16/20\%$. Orange, electrons. Green, D. Blue, H. Thick black line, total absorption.}
  \label{fig6}
\end{figure}

Figure 4 shows the absorption profiles for the five values of $\eta$. Three common features emerge from the two rows. First, the H channel always dominates, with its absorption peak moving outward from $\rho\approx0.1$ to $\rho\approx0.2$ as $\eta$ increases and with the same direction and magnitude of the shift in both codes. Second, the D channel peak collapses rapidly with increasing $\eta$, consistent with the changes in power absorption fractions in the next subsection. Third, the electron channel develops a secondary structure at $\rho\approx0.3$--0.45 that strengthens with $\eta$, which is the signature of IBW absorption by electron Landau damping.

\subsubsection{Benchmark of the total deposited power profile versus $\eta$}

\begin{figure}[htbp]
  \centering
  \includegraphics[width=\textwidth]{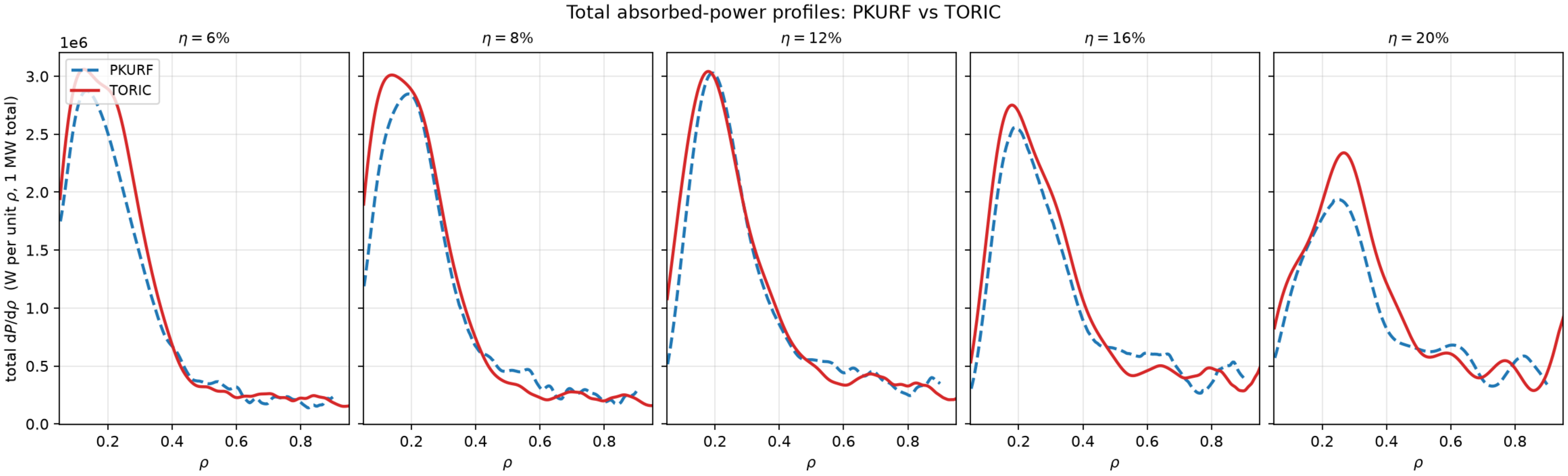}
  \caption{Total deposited power profile (sum of the three channels) for the five values of $\eta$. Blue dashed lines, PKURF. Red solid lines, TORIC. All panels share the same vertical axis.}
  \label{fig7}
\end{figure}

\begin{table}[htbp]
  \centering
  \caption{Channel power absorption fractions versus $\eta$ (each cell lists PKURF / TORIC, in \%).}
  \label{tab3}
  \small
  \setlength{\tabcolsep}{4.5pt}
  \begin{tabular}{lccccc}
  \hline
  $\eta$ & 6\% & 8\% & 12\% & 16\% & 20\% \\
  \hline
  D & 8.0 / 12.8 & 5.8 / 9.4 & 3.3 / 5.2 & 2.2 / 3.4 & 1.8 / 2.6 \\
  H & 77.1 / 72.5 & 78.3 / 76.3 & 79.8 / 77.3 & 77.2 / 77.4 & 75.3 / 75.5 \\
  Electron & 14.9 / 14.7 & 15.9 / 14.2 & 16.9 / 17.5 & 20.6 / 19.2 & 22.9 / 21.9 \\
  \hline
  \end{tabular}
\end{table}

The total deposited power profiles in figure 5 coincide point by point, and the channel power absorption fractions in table \ref{tab3} follow three trends that agree between the two codes. The D channel decreases steeply with $\eta$ ($8.0\%\to1.8\%$ and $12.8\%\to2.6\%$), because a higher $\eta$ moves the ion--ion hybrid layer outward and degrades the resonance condition of the deuterium fundamental, while the H channel peaks at $\eta\approx8\%$--$12\%$ with the same peak position in both codes. The electron channel increases monotonically (from $\approx15\%$ to $\approx22\%$), because a larger $\eta$ increases the fraction of power that undergoes mode conversion into the IBW and is absorbed by electron Landau damping.

The electron channel agrees with TORIC at all five values of $\eta$ (deviation $\le1.7$ pp), consistent with the pointwise coincidence of the total profiles in figure 5. The differences are concentrated in the partition between D and H, and the PKURF D power absorption fraction is systematically lower than that of TORIC (a difference of 4.8 pp at low $\eta$, narrowing to 0.8 pp at high $\eta$), with the missing power absorption fraction transferred to H ($\Delta D\approx-\Delta H$). This difference reflects the radial distribution of the D channel. Both sides in figure 5 are normalized within $\rho\le0.9$, because the native integration ranges differ between the two codes. The sum of the three PKURF channels decreases from 97\% to 82\% as $\eta$ increases.

\subsection{Electron Landau damping of the IBW and the poloidal resolution}

\subsubsection{The IBW component in electron absorption}

The electron Landau damping of the IBW originates from the parallel component of the dielectric tensor. It grows rapidly with $k_\perp$ and is not captured by the second order FLR expansion, so it must be added separately to $\sigma_{\mathrm{i}}^{(2)}$ through the electron Landau damping factor $z_{\mathrm{eld}}=\mathrm{Im}[S/(n_\perp^2-P)]$. This term contributes 1.604\% of the absorbed power in the benchmark case.

We established the need for this term by comparing the PKURF electron absorption with that of TORIC term by term. The per species decompositions satisfy $\sum_s L_s=L-1$ and $\sum_s P_s=P-1$. The electron Landau damping term $P_e^{(0)}$ and the TTMP term $P_e^{TT}$ both yield positive absorption with the correct sign. The prefactors of $\lambda_{\mathrm{e}}^{(0)}$ and $\zeta_{\mathrm{e}}^{(0)}$ agree with equation (32) of Brambilla \cite{ref4}. The second order electron FLR corrections are of order $10^{-4}$, two orders of magnitude smaller than the ion terms, and cannot account for the observed difference. The PKURF and TORIC Nyquist wavenumbers are 3491 and 2824 $\mathrm{m^{-1}}$, both far above the 800 $\mathrm{m^{-1}}$ range of the IBW branch. The interpolation scheme and the wave field ($\gamma(\mathrm{Re}\,E_-)=0.917$) are also consistent between the codes. The remaining difference is therefore attributed to the $\delta\sigma^{(2)}$ term of equation (81) of Brambilla \cite{ref4}.

The term is applied only where $\operatorname{Re}(n_\perp^2)>0$, the IBW propagation region, so it does not act in the mode conversion layer or the fast wave reflection region. The IBW electron Landau damping power is recorded separately and compared directly with the TORIC \texttt{TPwEIBW} output. Brambilla also gives a stochastic ion Landau damping term (equation (84)), intended for cases at low $n_\varphi$ in which the IBW is not fully damped before reaching the boundary. The code includes it following the original expression, but TORIC uses the electron form at the corresponding location and has no independent ion channel, so the comparison does not include this term. The Alfv\'en wave resonance (AWR) regularization (equation (86)) is not included. No AWR quantity appears in the TORIC output for the reference case, and its effect on the power balance is negligible at $K_{\mathrm{awr}}\simeq0.1$.

\begin{figure}[htbp]
  \centering
  \includegraphics[width=\textwidth]{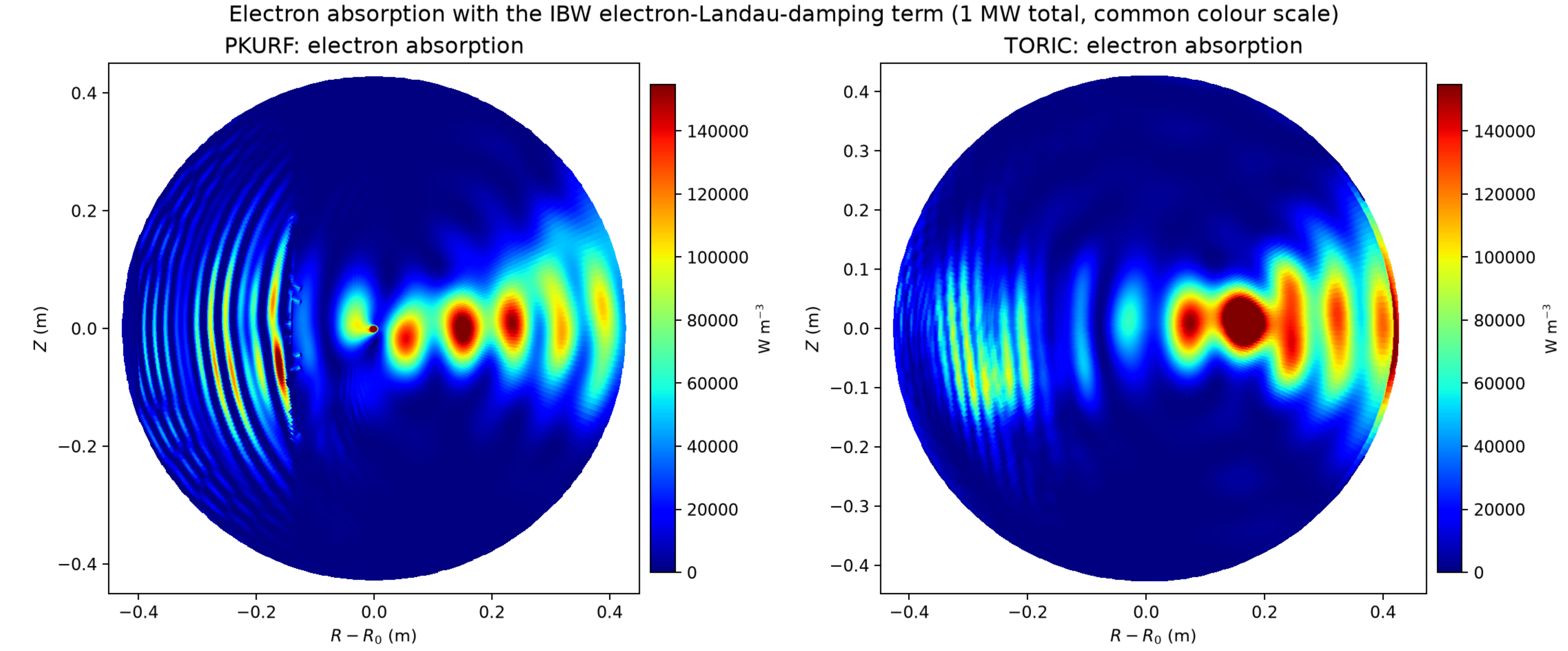}
  \caption{Electron absorption distribution. The left panel shows PKURF and the right panel shows TORIC (common colour scale, with the total absorbed power normalized to 1 MW).}
  \label{fig4}
\end{figure}

Both sides exhibit fine stripes on the high field side with matching positions and spacing, the deposition spots on the midplane correspond one to one, and the changes in the benchmark metrics upon adding the term are listed in table \ref{tab2}.

\begin{table}[htbp]
  \centering
  \caption{Changes in the benchmark metrics upon adding the electron Landau damping term of the mode converted ion Bernstein wave (IBW).}
  \label{tab2}
  \small
  \begin{tabular}{>{\raggedright\arraybackslash}p{4.4cm}>{\raggedright\arraybackslash}p{6.2cm}l}
  \hline
  Metric & PKURF & TORIC \\
  \hline
  IBW electron Landau damping channel power absorption fraction & 1.604 \% & 1.604 \% \\
  Power absorption fraction located on the high field side & 100 \% & 100 \% \\
  Complex coherence $\gamma(\mathrm{Re}\,E_\zeta)$ & $0.355 \to 0.4225$ ($N_\theta=360$), and $0.471$ ($N_\theta=256$ reference config) & --- \\
  Fast wave coherence (expected unchanged) & $\gamma(\mathrm{Re}\,E_+)$ 0.8140 $\to$ 0.8151, and $\gamma(\mathrm{Re}\,E_-)$ 0.9165 $\to$ 0.9168 & --- \\
  Change in coupled power & 0.02 \% & --- \\
  \hline
  \end{tabular}

  \smallskip
  {\footnotesize The before$\to$after values of the coherences in this table are compared within the same configuration. The fast wave entries refer to the $N_\theta=256$ reference configuration, and the $\gamma(\mathrm{Re}\,E_\zeta)$ entry to the $N_\theta=360$ configuration. The PKURF IBW power absorption fraction is obtained with the calibrated correction described in section 2.1.3, and the TORIC value is the reference used for that calibration.}
\end{table}

The fast wave coherences change by less than 0.2\% and the coupled power by 0.02\% (table \ref{tab2}).

Analysis in wavenumber space further supports the assignment of this absorption to the IBW. A sliding window fast Fourier transform (FFT) along the radial direction places the short wavelength IBW branch at $k_\perp\approx600$–$800\ \mathrm{m^{-1}}$, concentrated near the inner midplane, consistent with the radial interval of the high field side stripes in figure 6. The dominant wavenumber of the fast wave component agrees between the two codes at all radial positions.

\subsection{Computational performance}

The PKURF grid, $N_r=501$ and $N_\theta=256$, matches the TORIC discretization (\texttt{ThetaDim}$=256$, \texttt{NmodDimID}$=127$), so the two codes use the same poloidal grid resolution. All timings below were obtained on the same node and with the same compiler family (GCC 8.5, with \texttt{-O2}), and both codes use FFT libraries (FFTW for TORIC and MKL for PKURF). The comparison baseline is equal core count at equal resolution.

TORIC solves one toroidal mode at a time, so changing $n_\varphi$ changes only the matrix coefficients, not the problem size, and the measured wall time changes from 24.77 s to 24.73 s when $n_\varphi$ goes from 12 to 18, a difference of 0.2\%. The toroidal mode number therefore does not enter the timing, and aligning the poloidal bandwidth does not affect the comparison.

\begin{table}[htbp]
  \centering
  \caption{TORIC serial timings (standalone analytical equilibrium case, 453 radial points).}
  \label{tab4}
  \small
  \begin{tabular}{lcccc}
  \hline
  $N_\theta$ & $N_m$ & Wall time (s) & Direct solve (s) & Solve fraction \\
  \hline
  64 & 31 & 24.8 & 14.1 & 57.0\% \\
  128 & 63 & 127.3 & 89.9 & 70.6\% \\
  256 & 127 & 797.5 & 597.6 & 74.9\% \\
  \hline
  \end{tabular}
\end{table}

\begin{table}[htbp]
  \centering
  \caption{PKURF thread scaling (2.5 T benchmark case, $N_r=501$, $N_\theta=256$, $n_\varphi=18$).}
  \label{tab5}
  \small
  \begin{tabular}{lccccccc}
  \hline
  OpenMP threads & 1 & 2 & 4 & 8 & 16 & 32 & 64 \\
  \hline
  Wall time (s) & 486.9 & 248.6 & 165.6 & 90.2 & 44.5 & 26.1 & 16.9 \\
  Speedup & 1.00 & 1.96 & 2.94 & 5.40 & 10.95 & 18.66 & 28.88 \\
  Parallel efficiency & 1.00 & 0.98 & 0.74 & 0.67 & 0.68 & 0.58 & 0.45 \\
  \hline
  \end{tabular}
\end{table}

\begin{figure}[htbp]
  \centering
  \includegraphics[width=\textwidth]{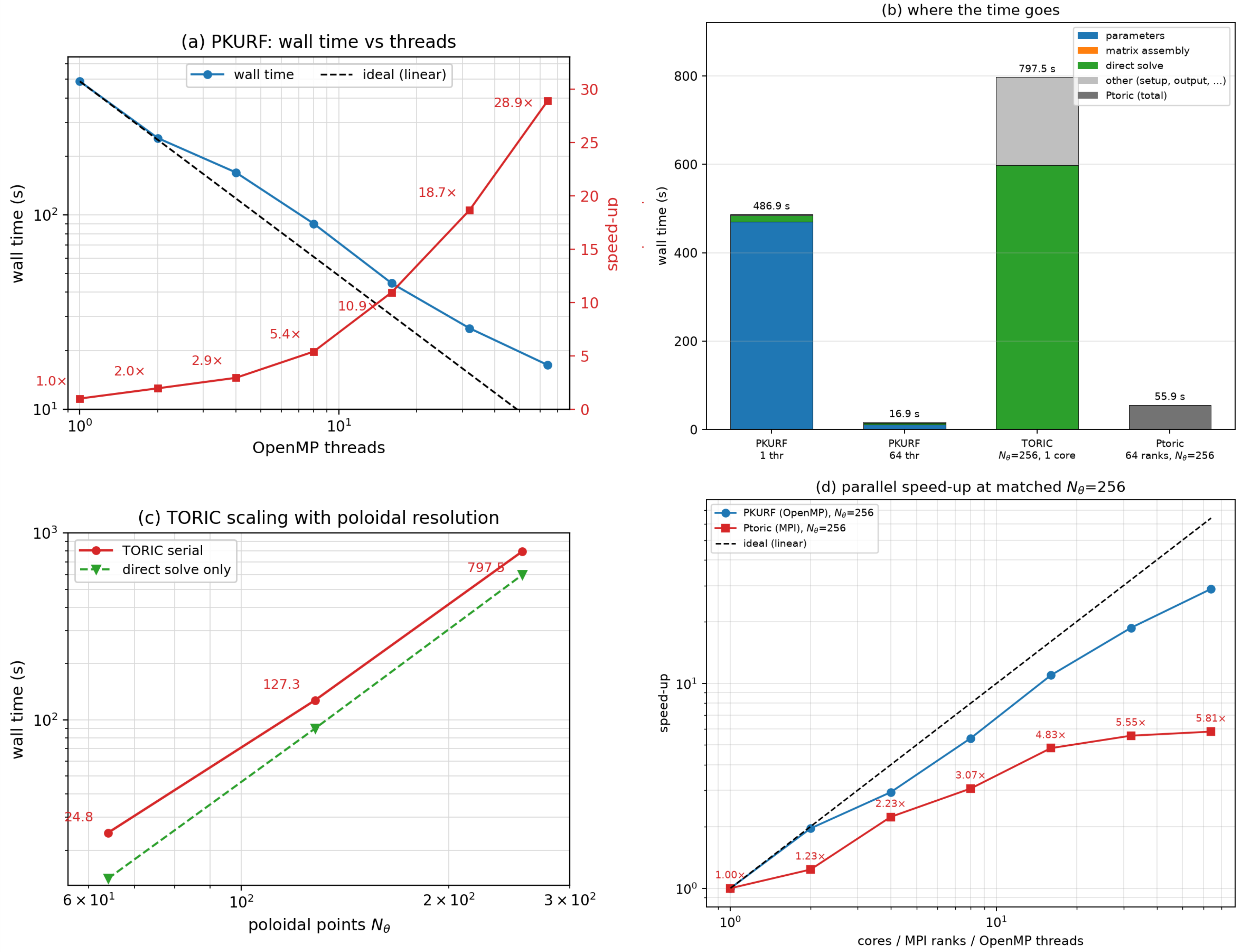}
  \caption{Computational performance. (a) PKURF wall time and speedup versus OpenMP threads, with ideal linear scaling dashed. (b) Time breakdown for PKURF and TORIC. (c) TORIC wall time and direct solve time versus poloidal points. (d) Parallel speedup of PKURF and \texttt{Ptoric} versus cores.}
  \label{fig8}
\end{figure}

The two codes have different cost structures. In figure \ref{fig8}(b), the bars separate pointwise parameter evaluation, matrix assembly, direct solve, and other costs. For PKURF, 470.7 s of the 486.9 s single thread time, that is, 96.7\%, goes to the pointwise evaluation of the plasma dielectric tensor, which is independent at every grid point and has no data dependencies, leaving 2.8\% for assembling and solving the global system. For TORIC, the runtime is dominated by the direct factorization of a banded matrix, and the share of time spent there rises monotonically with the poloidal resolution, reaching 57.0\% at $N_\theta=64$, 70.6\% at 128, and 74.9\% at 256. The reason is that the coupling among poloidal modes makes the matrix bandwidth grow with the number of modes, so the factorization cost grows steeply as the grid is refined. PKURF places almost all of its work in the step that is easiest to parallelize, while TORIC places most of its work in the step that is hardest to parallelize.

This difference shows up directly when both codes run the same case ($N_\theta=256$) on the same node with the same number of cores. Table \ref{tab6} lists the equal core comparison. At 16 cores PKURF is 1.5 times faster than \texttt{Ptoric}, the bundled MPI parallel version of TORIC (MPI + ScaLAPACK). At 32 cores it is 2.2 times faster, and at 64 cores 3.3 times faster. Over its full calibration \texttt{Ptoric} goes from 325.1 s on 1 process to 55.9 s on 64 processes, a speedup of 5.81 and a parallel efficiency of 9\%, while PKURF reaches a speedup of 28.88 at 64 threads, a parallel efficiency of 45\%. Table \ref{tab5} lists the PKURF thread scaling. The PKURF lead grows with the core count because the two codes place their work in different steps.

\begin{table}[htbp]
  \centering
  \caption{Equal core comparison for the $N_\theta=256$ case on the same node.}
  \label{tab6}
  \small
  \begin{tabular}{lccc}
  \hline
  Cores & PKURF (OpenMP) & \texttt{Ptoric} (MPI + ScaLAPACK) & PKURF lead \\
  \hline
  16 & 44.5 s & 67.4 s & $1.5\times$ \\
  32 & 26.1 s & 58.6 s & $2.2\times$ \\
  64 & 16.9 s & 55.9 s & $3.3\times$ \\
  \hline
  \end{tabular}
\end{table}

The advantage also grows with resolution. In table \ref{tab4} the TORIC solve fraction rises from 57\% to 75\% between $N_\theta=64$ and 256, so the denser the grid, the larger the share of time that goes to the least parallelizable step. For PKURF, refining the grid adds work to the pointwise parameter evaluation, which stays parallel (the sparse direct solve is itself multithreaded by PARDISO). Resolving the electron Landau damping of the IBW requires a sufficient poloidal bandwidth, and bandwidth is the most expensive direction for TORIC. PKURF solves $E_\parallel$ on the same grid without poloidal spectral truncation, so its bandwidth ($|m|\le N_\theta/2$) can be refined freely.

\clearpage

\section{Application to a real equilibrium}

\subsection{Case definition and computational setup}

The benchmark above uses a circular cross section with a polar $(\psi,\theta)$ grid and a prescribed antenna arc. A production run must instead start from an experimental equilibrium, keep the antenna at its real position in front of the first wall, and deliver a field from the magnetic axis to the wall. This section reports such a run for EAST discharge \#112519 at $t=4.500$ s \cite{ref24}. The core uses a warm fluid description with second order finite Larmor radius corrections (FLR2) and is coupled to an unstructured finite element region out to the first wall. The run therefore tests the geometry handling and the coupling over the whole plasma. Its purpose is to resolve the left hand field structure, and power deposition is outside its scope.

The discharge is heated at 37.0 MHz with two antennas at 1.1 MW each. The equilibrium has $R_0=1.9468$ m, $B_0=2.281$ T, $I_p=0.397$ MA, and $q_0=2.14$. The central density and temperatures are $n_e(0)=6.20\times10^{19}\ \mathrm{m^{-3}}$, $T_e(0)=3980$ eV, and $T_i(0)=1624$ eV. The species mixture is $2.70\%$ H, about $70\%$ D, and C ($Z=6$), with $Z_{\mathrm{eff}}=2.6$. At 37.0 MHz the resonance condition $\omega=e|B|/m_p$ gives $|B|=2.427$ T, which lies at $R=1.835$ m on the midplane. Because $\Omega_{cH}=2\Omega_{cD}$, the hydrogen fundamental and the deuterium second harmonic coincide on this flux surface. The position agrees with the value $R\approx1.85$ m quoted for this discharge \cite{ref24}.

The computational domain combines an FDFD core and a summation by parts (SBP) buffer on a 2.50 mm grid, together with an unstructured finite element region that extends to the wall. The dotted curve in figure \ref{fig9} marks the $\psi_{\mathrm{N}}=0.90$ interface, and the solid curve marks the SBP--FEM interface and wall. The antenna current is prescribed on the strap surface. The antenna is a finite width arc with its centre at $R=2.1525$ m, radius 0.18 m, and poloidal extent $\pm0.5$ rad, so the front of the strap lies at $R=2.3325$ m, 4.4 cm from the separatrix and 2.9 cm from the first wall. This reproduces the 4.5--5 cm limiter--separatrix gap of the reference discharge \cite{ref16}. The toroidal mode number is $n_\varphi=+18$, as in the benchmark. With the phasor convention $e^{i n_\varphi\varphi-i\omega t}$ and the negative toroidal field of this equilibrium, the left hand component $E_{\mathrm{L}}=(E_R+iE_Z)/\sqrt{2}$ rotates with the ions.

\begin{table}[htbp]
  \centering
  \caption{Parameters of the EAST \#112519 whole plasma run.}
  \label{tab7}
  \small
  \setlength{\tabcolsep}{4pt}
  \begin{tabular}{>{\raggedright\arraybackslash}p{4.6cm}>{\raggedright\arraybackslash}p{8.0cm}}
  \hline
  Toroidal field on axis & $B_0\approx2.281$ T \\
  Major radius & $R_0=1.9468$ m \\
  Plasma current / safety factor & $I_p=0.397$ MA / $q_0=2.14$ \\
  Frequency & $f=37.0$ MHz \\
  Toroidal mode number & $n_\varphi=+18$ \\
  Species mixture & $2.70\%$ H, $70\%$ D, C ($Z=6$), $Z_{\mathrm{eff}}=2.6$ \\
  Central density & $n_e(0)=6.20\times10^{19}\ \mathrm{m^{-3}}$ \\
  Central temperatures & $T_e(0)=3980$ eV, $T_i(0)=1624$ eV \\
  H fundamental / D second harmonic & $|B|=2.427$ T at $R=1.835$ m (midplane) \\
  Core model & warm fluid FLR2 on a 2.50 mm grid \\
  Interfaces & $\psi_{\mathrm{N}}=0.90$ and SBP--FEM (figure \ref{fig9}) \\
  Exterior region & unstructured finite element to the first wall \\
  Antenna arc centre / front & $R=2.1525$ m / $R=2.3325$ m \\
  Antenna radius / poloidal extent & 0.18 m / $\pm0.5$ rad \\
  \hline
  \end{tabular}
\end{table}

\subsection{Left hand field structure}

\begin{figure}[htbp]
  \centering
  \includegraphics[width=\textwidth]{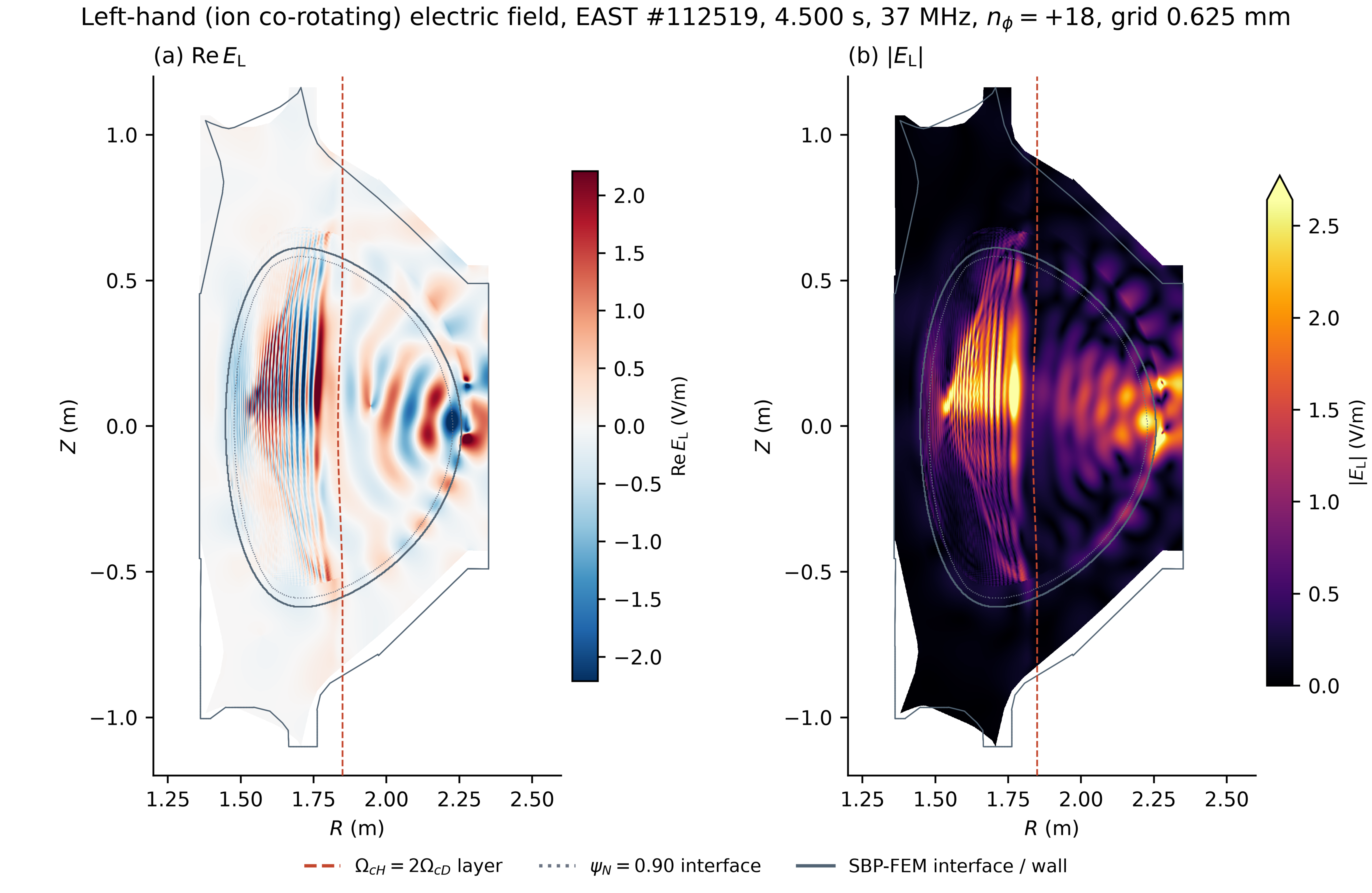}
  \caption{Left hand circular electric field at 0.625 mm grid spacing for EAST discharge \#112519 at $t=4.500$ s and $n_\varphi=+18$. (a) $\mathrm{Re}\,E_{\mathrm{L}}$ and (b) $|E_{\mathrm{L}}|$, with $E_{\mathrm{L}}=(E_R+iE_Z)/\sqrt{2}$. Red dashed curve, $\Omega_{cH}=2\Omega_{cD}$ layer. Dotted curve, $\psi_{\mathrm{N}}=0.90$ interface. Solid curve, SBP--FEM interface and wall. The colour scales are clipped.}
  \label{fig9}
\end{figure}

Figure \ref{fig9} shows the left hand field $E_{\mathrm{L}}$ over the whole plasma at 0.625 mm grid spacing. The amplitude is strongly localized, with a maximum of $6.51\ \mathrm{V\,m^{-1}}$ at $(R,Z)=(1.567,0.010)$ m, just inside the resonance layer, and along the midplane the field decays by more than a factor of three toward the separatrix. The maximum in the exterior finite element region is $3.95\ \mathrm{V\,m^{-1}}$. Inside the layer the phase resolved map resolves an almost vertical short wavelength structure with $k_R\approx334\ \mathrm{m^{-1}}$ ($\lambda\approx19$ mm, about 30 cells at the 0.625 mm grid spacing). This is the mode converted ion Bernstein branch, while outside the layer the field is smooth, with a radial scale of about 10 cm or more, which is the launched fast wave.

\subsection{Polarization across the conversion layer}

\begin{figure}[htbp]
  \centering
  \includegraphics[width=\textwidth]{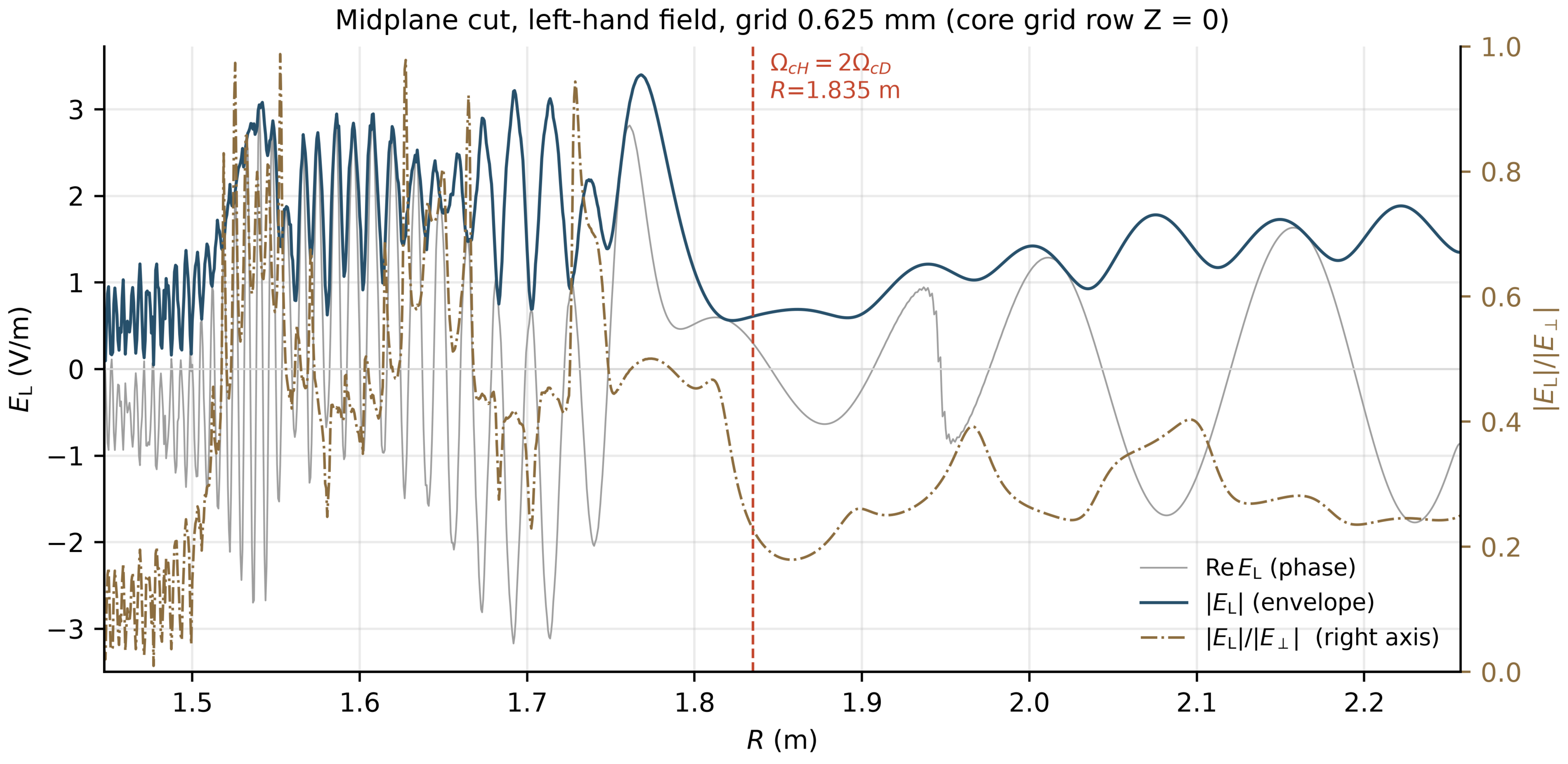}
  \caption{Midplane cut of the left hand field at $Z=0$ on the 0.625 mm grid. Grey curve, $\mathrm{Re}\,E_{\mathrm{L}}$. Dark curve, $|E_{\mathrm{L}}|$. Dash dotted curve, fraction $|E_{\mathrm{L}}|/|E_\perp|$ on the right axis. The red dashed line marks the $\Omega_{cH}=2\Omega_{cD}$ layer at $R=1.835$ m.}
  \label{fig10}
\end{figure}

The polarization changes character across the layer, as figure \ref{fig10} shows in the midplane cut. The fraction $|E_{\mathrm{L}}|/|E_\perp|$, with $|E_\perp|^2=|E_{\mathrm{L}}|^2+|E_R|^2$, is $0.47$ on average in $R=1.52$--$1.82$ m and $0.79$ at the 90th percentile, but only $0.23$ for $R>1.85$ m. The condition $|E_{\mathrm{L}}|>|E_R|$ holds at $16.8\%$ of the nodes inside the layer and at $1.7\%$ outside it. The median over the whole core is $0.298$. In the midplane cut $E_{\mathrm{L}}$ peaks at $R\approx1.55$--$1.78$ m, just inside the layer, where the fraction rises to $0.6$--$0.8$. For $R>1.85$ m it falls to $0.2$--$0.35$ and only a long wavelength residual with $\lambda\gtrsim10$ cm remains.

\subsection{Interpretation and scope}

At 37 MHz and $B_0\approx2.28$ T, the hydrogen fundamental and the deuterium second harmonic coincide at $R\approx1.85$ m \cite{ref24}. With $n_H\approx2.7\%\,n_e$ and $n_D\approx70\%\,n_e$, the absorbed power is carried by second harmonic damping on the majority deuterium rather than by fundamental minority heating. The heating is at the second harmonic \cite{ref24}. The left hand field is correspondingly large in the conversion layer, where the mode converted branch is excited and the fraction $|E_{\mathrm{L}}|/|E_\perp|$ reaches $0.6$--$0.8$, while the volume averaged field remains dominated by the right hand component. Second harmonic damping acts on the fast wave over an extended region around the $2\Omega_{cD}$ surface and does not require a left hand circularly polarized field. A field dominated by the right hand component is therefore the expected outcome for this heating scheme. The $E_{\mathrm{L}}$ map is a structural diagnostic that locates the mode converted branch created at the ion--ion hybrid layer, and it is not a map of the deposited power.

The amplitudes refer to the prescribed antenna drive and are not calibrated to the $2\times1.1$ MW launched power. The core uses a warm fluid FLR2 description rather than the kinetic model of section 2, and no power deposition integral was evaluated for this run. The figures therefore describe the field structure, not the heating profile.

\section{Discussion and conclusions}

In this article, we have developed PKURF (Plasma Kinetics Upon Radio Frequency), a full wave solver for wave propagation, mode conversion, and power absorption of different plasma species in the ion cyclotron range in toroidal plasmas. The code employs a local kinetic dielectric tensor that includes second order finite Larmor radius effects. It solves the full wave equation using a toroidal mode expansion and the finite-difference frequency-domain (FDFD) method in the poloidal cross section, and reconstructs the electric field and the ion and electron power absorption for each channel from the same set of dielectric tensor coefficients. A complete computational chain is established. It runs from the local dielectric tensor and two dimensional wave field to multispecies power deposition.

In the simplified EAST 2.5 T benchmark case, PKURF reproduces the antenna launched fast wave propagation and attenuation and the conversion to ion Bernstein waves. It also reproduces the propagation of the converted short wavelength structures. Compared with those from the established full wave solver TORIC, the PKURF wave field results agree closely in wave front position, mode conversion region, short wavelength wave trains, and attenuation trends. In terms of power absorption, PKURF and TORIC give consistent locations of the principal absorption peaks and radial ranges of total power deposition. Both codes predict hydrogen absorption as the dominant channel, at approximately 70\% of the absorbed power, and the spatial distributions of the deposition agree in each species. A whole plasma run for EAST discharge \#112519 (section 4), with a warm fluid FLR2 core and an SBP--FEM exterior, resolves the left hand field in the mode conversion layer and returns a field from the magnetic axis to the wall. The left hand component is amplified at the layer while the volume averaged field remains dominated by the right hand component, consistent with second harmonic heating of the majority deuterium.

Four results have been established. First, the fast wave and mode conversion field structures agree between PKURF and TORIC. Within the last closed flux surface, $\gamma(\mathrm{Re}\,E_-)=0.917$ and $\gamma(\mathrm{Re}\,E_+)=0.816$, with the radial wavelength, the positions of the oscillations, and the intervals and spacing of the IBW stripes all agreeing point by point. The inputs on the two sides were set independently, and $\gamma$ falls markedly when the frequency, H concentration, density, temperature, or $n_\varphi$ departs from the reference values, so the coherence also checks the operating parameters. Second, the power absorption fractions of the three channels agree between PKURF and TORIC to within 2.4 pp (D 15.74\% vs 14.49\%, H 67.72\% vs 70.07\%, electron 16.53\% vs 15.44\%). Third, the electron Landau damping of the IBW is included in the model and contributes 1.604\% of the absorbed power in the benchmark case. With this term, the IBW electron Landau damping power absorption fraction agrees with TORIC (1.604\% vs 1.604\%) under the calibration described in section 2.1.3. The high field side proportion also agrees (100\% vs 100\%). The coherence $\gamma(\mathrm{Re}\,E_\zeta)$ rises from 0.355 to 0.4225 at $N_\theta=360$ and reaches 0.471 in the reference configuration. Fourth, the above consistency is reproduced in an independent parameter scan. With the minority concentration scanned from $\eta=6\%$ to 20\%, the trends of the power absorption fractions agree with TORIC. The electron channel agrees at all five values of $\eta$ to within 1.7 pp, and the total deposition profiles coincide point by point, with the differences concentrated in the D/H partition ($\Delta D\approx-\Delta H$, up to 4.8 pp, see section 3.3). The consistency shown in sections 3.2--3.4 therefore extends beyond a single operating point.

In this benchmark, the numerical method adopted in PKURF improves full wave computational efficiency. It retains the key kinetic effects. Compared with spectral methods that require a large number of poloidal Fourier modes to represent short wavelength structures, the two dimensional finite-difference frequency-domain (FDFD) method represents the poloidal wave field directly on the spatial grid, which avoids global coupling among poloidal modes and the difficulty of reconstructing short wavelength structures after modal truncation. Compared with finite element methods, the finite-difference frequency-domain formulation also makes it easier to incorporate the spatial differential terms of a complex kinetic dielectric tensor into the discretized equations, and to include kinetic processes such as mode conversion consistently. In the present benchmark, PKURF accurately reproduces the principal wave field and power deposition characteristics obtained with TORIC and resolves the conversion from FW to IBW and the subsequent IBW short wavelength structures, which indicates that PKURF provides a full wave simulation framework that balances computational efficiency with kinetic description accuracy.

A second conclusion concerns computational performance. At matched poloidal resolution and equal core count, PKURF leads in parallel efficiency by 1.5 times at 16 cores, 2.2 times at 32 cores, and 3.3 times at 64 cores (parallel efficiency 45\% versus 9\%), and the gap grows with both the core count and the poloidal resolution. The difference comes from the cost structure dictated by the discretization. The pointwise parameter evaluation that takes 96.7\% of the PKURF single core time has no data dependencies and parallelizes naturally, while the cost of spectral expansion implementations falls on the banded matrix direct factorization, which does not parallelize well, with its share rising from 57\% to 75\% with $N_\theta$.

The solver developed here provides a new approach to core ICRH full wave simulation. It uses a finite-difference frequency-domain method that is faster than spectral methods and avoids the truncation of poloidal modes. The dielectric tensor includes second order FLR effects, so the model is kinetic and can describe IBWs. The kinetic model uses a local dielectric tensor with the standard plasma dispersion function. The core and edge coupling framework already implemented provides a more accurate treatment of boundary conditions. We will build on this framework to implement a more complete kinetic dielectric tensor in the core, apply the solver to other frequency bands, and develop a fully three dimensional finite difference full wave solver.

\appendix

\section{Program summary}
\label{app:program}

\noindent\textbf{Program title.} PKURF (Plasma Kinetics Upon Radio Frequency).

\noindent\textbf{Nature of problem.} Ion cyclotron resonance heating modelling requires a consistent solution of the wave field and the power deposition in a two dimensional poloidal cross section of a toroidal, multispecies, finite temperature plasma. The wave physics couples fast wave propagation, mode conversion to ion Bernstein waves, and kinetic damping by ions and electrons. The problem is demanding because the kinetic dielectric tensor is sensitive to the local magnetic field, density, and temperature, and because mode conversion generates short wavelength structures that must be resolved without arbitrary spectral truncation.

\noindent\textbf{Solution method.} PKURF solves the linear frequency domain Maxwell--Vlasov problem separately for each toroidal mode number. The plasma dielectric tensor retains second order finite Larmor radius effects, with the standard plasma dispersion function evaluated locally at each grid point, following the Swanson--Colestock--Kashuba model of Brambilla \cite{ref4}. The wave equation is discretized with the finite-difference frequency-domain (FDFD) method on a two dimensional polar $(\psi,\theta)$ grid, with second order accuracy and magnetic axis regularity conditions, and is driven by an antenna current source. The resulting sparse complex nonsymmetric linear system is assembled with OpenMP and solved with the PARDISO sparse direct solver. The ion and electron power absorption in each channel is computed from the same dielectric tensor coefficients. The code has been compared with TORIC in a D(H) mode conversion discharge similar to EAST.

\noindent\textbf{Unusual features.} The toroidal modes are decoupled and are superposed in postprocessing. The geometry is prescribed through an external antenna point set. The polar grid has a coordinate singularity at the magnetic axis, which is excluded or capped in the colour scale when plotting the power density near the axis. An $R$--$Z$ version, in which the magnetic axis is an ordinary grid point, is also available and is applied to a real equilibrium in section 4. The IBW electron Landau damping term follows the implementation in TORIC to ensure comparable results across codes.

\noindent\textbf{Programming language.} C++ with OpenMP and the Intel oneAPI Math Kernel Library (PARDISO).

\section{TORIC governing equations}
\label{app:toric}

TORIC solves the linear frequency domain Maxwell--Vlasov problem in the ion cyclotron range with the SCK approximation \cite{ref4}. In the notation of section 2, the wave equation is
\[
\nabla\times\nabla\times\mathbf{E}
=\frac{\omega^2}{c^2}\left(\mathbf{E}+\frac{i}{\omega\varepsilon_0}\mathbf{J}^{\mathrm{P}}\right)+\mathbf{S}_{\mathrm{ant}},
\]
and the high frequency plasma current is expanded as
\[
\mathbf{J}^{\mathrm{P}}=\mathbf{J}^{(0)}+\mathbf{J}^{(2)}.
\]
In the local Stix frame $(\mathbf{u}_\psi,\mathbf{u}_\eta,\mathbf{u}_\zeta)$, with $\mathbf{u}_\zeta$ along the equilibrium magnetic field, the zero order dielectric tensor is
\[
\mathbf{E}+\frac{i}{\omega\varepsilon_0}\mathbf{J}^{(0)}
=(S E_\psi-iD E_\eta)\mathbf{u}_\psi
+(iD E_\psi+S E_\eta)\mathbf{u}_\eta
+P E_\zeta\mathbf{u}_\zeta,
\]
where $S=(R+L)/2$ and $D=(R-L)/2$. The quantities $R$, $L$, and $P$ are integral operators along the unperturbed particle orbits. These orbit integrals produce the toroidal resonance broadening and the parallel nonlocal effects that are absent in the local $Z$-function model of section 2.1.3.

The ion second order current has the SCK form. It is built from the operators $\lambda^{(2)}$ and $\rho^{(2)}$, combined as
\[
\sigma^{(2)}=\frac{\rho^{(2)}+\lambda^{(2)}}{2},\qquad
\delta^{(2)}=\frac{\rho^{(2)}-\lambda^{(2)}}{2}.
\]
The operator $\lambda^{(2)}$ contains the orbit integral resonant at $\omega=2\Omega_{ci}$, and $\rho^{(2)}$ contains the factor $\omega/(\omega+2\Omega_{ci})$. The electron second order current contains the magnetic pumping term and a mixed term with electron Landau damping. The power deposited in each channel follows from the same dielectric tensor coefficients.

Numerically, TORIC expands the wave field in a truncated Fourier series in the poloidal angle and uses cubic finite elements in the radial coordinate \cite{ref4}. The poloidal spectral representation makes the orbit integrals tractable, but it couples many poloidal modes, so the poloidal mode number must be truncated. This is the truncation discussed in section 5.

\ack{The authors thank Julien Hillairet, Xiaogang Wang, Hua Yang, Lan Yin, Zhibin Guo, Rongjie Hong, Juan Huang, Ming Xu, Lingfeng Lu, Huasheng Xie, Jian Bao, Hua Zhou, Yilin Li, Zhuoqi Liu, Zijian Bian, Jiahui Zhang, Ge Wang, Sizhe Duan, Yihai Liao, Lihua Zheng, Zhi Li, Hiro Bhattarai, Zikai Huang, Mingrui Xia, Songqin Zhang, Yuehao Ma, Tiannan Wu, Yifan Feng, Junzhe Liu, Xiaobo Li, Yunfei Zhao, and Ziheng Zhou for helpful discussions.}

\funding{This work was supported by the National MCF Energy R\&D Program of China (Grant No.2025YFE03000100).}

\data{The data that support the findings of this study are available from the corresponding author upon reasonable request.}

\bibliographystyle{iopart-num}
\bibliography{NF_refs}

@article{ref1,
  author = {Perkins, F.W.},
  title = {Heating tokamaks via the ion-cyclotron and ion-ion hybrid resonances},
  journal = {Nucl. Fusion},
  volume = {17},
  pages = {1197-1224},
  year = {1977},
  doi = {10.1088/0029-5515/17/6/008}
}

@article{ref2,
  author = {Jaeger, E. F. and Berry, L. A. and D'Azevedo, E. and Batchelor, D. B. and Carter, M. D.},
  title = {All-orders spectral calculation of radio-frequency heating in two-dimensional toroidal plasmas},
  journal = {Phys. Plasmas},
  volume = {8},
  pages = {1573-1583},
  year = {2001},
  doi = {10.1063/1.1359516}
}

@article{ref3,
  author = {Brambilla, M},
  title = {Finite Larmor radius wave equations in Tokamak plasmas in the ion cyclotron frequency range},
  journal = {Plasma Phys. Control. Fusion},
  volume = {31},
  pages = {723-757},
  year = {1989},
  doi = {10.1088/0741-3335/31/5/004}
}

@article{ref4,
  author = {Brambilla, M},
  title = {Numerical simulation of ion cyclotron waves in tokamak plasmas},
  journal = {Plasma Phys. Control. Fusion},
  volume = {41},
  pages = {1-34},
  year = {1999},
  doi = {10.1088/0741-3335/41/1/002}
}

@article{ref5,
  author = {Bertelli, N. and Valeo, E.J. and Green, D.L. and Gorelenkova, M. and Phillips, C.K. and Podest{\`a}, M. and Lee, J.P. and Wright, J.C. and Jaeger, E.F.},
  title = {Full-wave simulations of ICRF heating regimes in toroidal plasma with non-Maxwellian distribution functions},
  journal = {Nucl. Fusion},
  volume = {57},
  pages = {056035},
  year = {2017},
  doi = {10.1088/1741-4326/aa66db}
}

@article{ref6,
  author = {Popovich, P. and Cooper, W.A. and Villard, L.},
  title = {A full-wave solver of the Maxwell's equations in 3D cold plasmas},
  journal = {Comput. Phys. Commun.},
  volume = {175},
  pages = {250-263},
  year = {2006},
  doi = {10.1016/j.cpc.2006.04.001}
}

@article{ref7,
  author = {Machielsen, M and Graves, J P and Cooper, W A},
  title = {ICRF modelling in 2D and 3D magnetic configurations using a hot plasma model},
  journal = {Plasma Phys. Control. Fusion},
  volume = {63},
  pages = {094002},
  year = {2021},
  doi = {10.1088/1361-6587/ac11b2}
}

@article{ref8,
  author = {Vallejos, P. and Johnson, T. and Ragona, R. and Hellsten, T. and Frassinetti, L.},
  title = {Effect of poloidal phasing on ion cyclotron resonance heating power absorption},
  journal = {Nucl. Fusion},
  volume = {59},
  pages = {076022},
  year = {2019},
  doi = {10.1088/1741-4326/ab1ab7}
}

@article{ref9,
  author = {Zaar, B. and Johnson, T. and Bilato, R. and Vallejos, P.},
  title = {Iterative addition of parallel non-local effects to full wave ICRF finite element models in axisymmetric tokamak plasmas},
  journal = {Nucl. Fusion},
  volume = {64},
  pages = {066017},
  year = {2024},
  doi = {10.1088/1741-4326/ad3c51}
}

@article{ref10,
  author = {Zhang, J.H. and Zhang, X.J. and Qin, C.M. and Zhang, W. and Yang, Y.Q.},
  title = {An alternative method to mimic mode conversion for ion cyclotron resonance heating},
  journal = {Nucl. Fusion},
  volume = {64},
  pages = {016034},
  year = {2024},
  doi = {10.1088/1741-4326/ad0f60}
}

@article{ref11,
  author = {Van Eester, Dirk and Lerche, E A},
  title = {Solving the all-FLR ICRH integro-differential wave equation as a high-order differential equation for studying combined ICRH-NBI heating},
  journal = {Nucl. Fusion},
  volume = {61},
  pages = {016024},
  year = {2021},
  doi = {10.1088/1741-4326/abbb68}
}

@article{ref12,
  author = {Bud{\'e}, R H S and Van Eester, D and van Dijk, J and Jaspers, R J E and Smolders, A B},
  title = {Accelerating simulations of electromagnetic waves in hot, magnetized fusion plasmas},
  journal = {Plasma Phys. Control. Fusion},
  volume = {63},
  pages = {035014},
  year = {2021},
  doi = {10.1088/1361-6587/abd619}
}

@article{ref13,
  author = {Sanchez-Villar, A. and Bai, Z. and Bertelli, N. and Bethel, E. W. and Hillairet, J. and Perciano, T. and Shiraiwa, S. and Wallace, G. M. and Wright, J. C.},
  title = {Machine learning enhanced predictions of ICRF heating: Overcoming numerical limitations via data curation},
  journal = {Phys. Plasmas},
  volume = {32},
  pages = {062504},
  year = {2025},
  doi = {10.1063/5.0268341}
}

@article{ref14,
  author = {Fu, Haohuan and Clapp, Robert G. and Lindtjorn, Olav and Wei, Tengpeng and Yang, Guangwen},
  title = {Revisiting finite difference and spectral migration methods on diverse parallel architectures},
  journal = {Comput. Geosci.},
  volume = {43},
  pages = {187-196},
  year = {2012},
  doi = {10.1016/j.cageo.2011.09.017}
}

@article{ref15,
  author = {Xie, Huasheng},
  title = {Rapid computation of the plasma dispersion function: Rational and multi-pole approximation, and improved accuracy},
  journal = {AIP Adv.},
  volume = {14},
  pages = {075007},
  year = {2024},
  doi = {10.1063/5.0216433}
}

@article{ref16,
  author = {Yang, H. and Zhang, W. and Zhang, X.J. and Zheng, L.H. and Yan, N. and Qian, J.P. and Ding, R. and Li, M.H.},
  title = {Experimental investigation of ICRF-edge plasma interactions and surface wave excitation during ICRF heating on EAST},
  journal = {Nucl. Fusion},
  volume = {65},
  pages = {116015},
  year = {2025},
  doi = {10.1088/1741-4326/ae0da2}
}

@article{ref17,
  author = {Bertelli, N. and Shiraiwa, S. and Helou, W. and Milanesio, D. and Tierens, W.},
  title = {Benchmark between antenna code TOPICA, RAPLICASOL and Petra-M for the ICRH ITER antenna},
  journal = {AIP Conf. Proc.},
  volume = {2984},
  pages = {060006},
  year = {2023},
  doi = {10.1063/5.0162415}
}

@article{ref18,
  author = {Petrov, Yu. V. and Harvey, R. W.},
  title = {A fully-neoclassical finite-orbit-width version of the CQL3D Fokker--Planck code},
  journal = {Plasma Phys. Control. Fusion},
  volume = {58},
  pages = {115001},
  year = {2016},
  doi = {10.1088/0741-3335/58/11/115001}
}

@article{ref19,
  author = {Bilato, R. and Brambilla, M. and Maj, O. and Horton, L. D. and Maggi, C. F. and Stober, J.},
  title = {Simulations of combined neutral beam injection and ion cyclotron heating with the TORIC-SSFPQL package},
  journal = {Nucl. Fusion},
  volume = {51},
  pages = {103034},
  year = {2011},
  doi = {10.1088/0029-5515/51/10/103034}
}

@article{ref20,
  author = {Hirvijoki, E. and Asunta, O. and Koskela, T. and Kurki-Suonio, T. and Miettunen, J. and Sipil{\"a}, S. and Snicker, A. and {\"A}k{\"a}slompolo, S.},
  title = {ASCOT: Solving the kinetic equation of minority particle species in tokamak plasmas},
  journal = {Comput. Phys. Commun.},
  volume = {185},
  pages = {1310--1321},
  year = {2014},
  doi = {10.1016/j.cpc.2014.01.014}
}

@incollection{ref21,
  author = {Hawryluk, R. J.},
  title = {An empirical approach to tokamak transport},
  booktitle = {Physics of Plasmas Close to Thermonuclear Conditions},
  publisher = {Commission of the European Communities},
  address = {Brussels},
  volume = {1},
  pages = {19},
  year = {1980}
}

@article{ref22,
  author = {Van Eester, Dirk and Maquet, Vincent and Reman, Bernard and Louche, Fabrice},
  title = {A framework for solving the ion cyclotron resonance heating wave and Fokker--Planck equations self-consistently},
  journal = {J. Plasma Phys.},
  volume = {92},
  pages = {e154},
  year = {2026},
  doi = {10.1017/S0022377826102487}
}

@article{ref23,
  author = {Bertelli, N. and Shiraiwa, S. and Ono, M.},
  title = {3D full wave fast wave modeling with realistic HHFW antenna geometry and SOL plasma in NSTX-U},
  journal = {Nucl. Fusion},
  volume = {62},
  pages = {126046},
  year = {2022},
  doi = {10.1088/1741-4326/ac9690}
}

@article{ref24,
  author = {Xu, A.D. and Xu, M.Y. and Li, Y.H. and Yu, T. and Zhang, J.Y. and Zhang, Y.B. and Zhang, Y.Q. and Pan, C.Y. and Hao, B.L. and Li, P. and Liu, Z.S. and Xu, X.T. and Wang, Z.Y. and Hong, X.Y. and Li, X.Q. and Huang, J. and Hu, L.Q. and Zhang, W. and Zhang, X.J. and Gorini, G. and Nocente, M. and Tardocchi, M. and Zhong, G.Q. and Fan, T.S. and Wan, B.N.},
  title = {Analysis of neutron emission during NBI--ICRF synergistic heating in EAST high neutron rate high $\beta_{P}$ discharges},
  journal = {Nucl. Fusion},
  volume = {66},
  pages = {126011},
  year = {2026},
  doi = {10.1088/1741-4326/aea0e3}
}

\end{document}